\documentclass{aastex631}
\usepackage{amsmath}
\usepackage{amssymb}

\usepackage{xcolor}

\usepackage{comment}
\usepackage[normalem]{ulem} % Use 'normalem' to protect italics
\newcommand{\beq}{\begin{equation}}
\newcommand{\eeq}{\end{equation}}

\shorttitle{Photohadronic Model of GRB 201216C}
\shortauthors{Sahu et al.}

\begin{document}

%\title{Testing the Photohadronic Model with the MAGIC Observations of GRB 201216C}

\title{A photohadronic interpretation of the MAGIC spectrum of GRB 201216C
}

\author[0000-0003-0038-5548]{Sarira Sahu}
\email{sarira@nucleares.unam.mx}
\affiliation{Instituto de Ciencias Nucleares, Universidad Nacional Aut\'onoma de M\'exico,\\ Circuito Exterior S/N, C.U., A. Postal 70-543, CDMX 04510, México.}

\author[0009-0001-2172-4556]{D. I. Páez-Sánchez}
\email{diana.paez@correo.nucleares.unam.mx}
\affiliation{Instituto de Ciencias Nucleares, Universidad Nacional Aut\'onoma de M\'exico,\\ Circuito Exterior S/N, C.U., A. Postal 70-543, CDMX 04510, México.}

\author[0009-0000-3300-9712]{L. Salvador Miranda}
\email{lsmiranda100@gmail.com}
\affiliation{Instituto de Ciencias Nucleares, Universidad Nacional Aut\'onoma de M\'exico,\\ Circuito Exterior S/N, C.U., A. Postal 70-543, CDMX 04510, México.}

\author{Kamil Nadaf}
\email{kamilnadaf.phy@gmail.com}
\affiliation{School of Astronomy and Space Science, Nanjing University, Nanjing 210093, People’s Republic of China
}

\author[0000-0002-6809-9575]{Dingrong Xiong}
\email{xiongdingrong@ynao.ac.cn}
\affiliation{Yunnan Observatories, Chinese Academy of Sciences, 396 Yangfangwang, Guandu District, Kunming, 650216, People's Republic of China}

\author[0000-0003-4111-5958]{Bin-Bin Zhang}
\email{bbzhang@nju.edu.cn}
\affiliation{School of Astronomy and Space Science, Nanjing University, Nanjing 210093, People’s Republic of China
}
\affiliation{Key Laboratory of Modern Astronomy and Astrophysics (Nanjing University), Ministry of Education, Nanjing 210046, People’s Republic of China
}
\affiliation{
Purple Mountain Observatory, Chinese Academy of Sciences, Nanjing 210023, People’s Republic of China
}

\begin{abstract}
Gamma-ray bursts (GRBs) are among the most energetic explosions in the universe, and recent
observations by ground-based Cherenkov detectors have confirmed their ability to emit photons in
the very high energy (VHE) regime. We apply the photohadronic model to explain the VHE gamma-ray spectrum of GRB 201216C at z = 1.1, the most distant VHE source detected so far by the MAGIC telescopes.
The observed spectrum is analyzed using three well-known extragalactic
background light (EBL) models
to account for the severe attenuation of TeV photons at cosmological distances. In all three cases, the model provides an excellent description of the observed spectrum, with a photon spectral index $\delta= 3.0$ that corresponds to the low-emission (baseline) state of the underlying VHE emission. The photohadronic interpretation matches the successes achieved for previous VHE bursts and offers
a physically robust alternative with only two free parameters ($F_0$ and $\delta$) compared to leptonic scenarios. We also examine the consistency of the VHE interpretation with lower-energy GBM and LAT flux constraints; their differing observation windows make this a conditional consistency check rather than a simultaneous broadband fit.
\end{abstract}


% =========================================================================
% SECTION 1: INTRODUCTION
% =====================================

\section{Introduction}
\label{sec:introduction}

Gamma-ray bursts (GRBs) are among the most energetic electromagnetic
explosions in the Universe. Discovered as brief flashes of hard X-rays and
soft gamma-rays~\citep{1973ApJ...182L..85K}, they exhibit an initial
\textit{prompt} phase followed by a long-lasting, multi-wavelength
\textit{afterglow}~\citep{1999PhR...314..575P}. The prompt emission is produced by internal dissipation
within the relativistic jet---typically internal shocks and/or magnetic
reconnection---and is dominated by keV--MeV synchrotron (and possibly
inverse-Compton) radiation, and the afterglow is initially dominated by
synchrotron emission from shock-accelerated electrons in the external
relativistic blast wave, and
spans from radio waves to GeV/TeV energies~\citep{1997ApJ...476..232M,1998ApJ...497L..17S,1999ApJ...519L..17S,2000ApJ...543..722L,2020NatAs...4..174B}. GRBs are classified as
short-duration ($\lesssim 2\,\mathrm{s}$) or long-duration
($\gtrsim 2\,\mathrm{s}$) according to $T_{90}$, the time interval containing
$90\%$ of the total photon counts~\citep{1993ApJ...413L.101K,2012ApJS..199...18P}. For decades, detecting afterglow emission in the very-high-energy
(VHE; $E \gtrsim 100\,\mathrm{GeV}$) band remained a primary goal
of high-energy astrophysics \citep{2001ApJ...548..787S,2001ApJ...559..110Z}. Ground-based Imaging
Atmospheric Cherenkov Telescopes (IACTs) and water-Cherenkov detectors have
opened that window~\citep{2009ARA&A..47..523H}. For a
comprehensive review of GRB physics, see also \citet{2018pgrb.book.....Z,2024Univ...10...57V}.

The paradigm of VHE observations from GRBs shifted dramatically with several
detections from long GRBs. The High Energy Stereoscopic System (H.E.S.S.)
detected the sub-TeV afterglow of
GRB~180720B~\citep{2019Natur.575..464A}, establishing that high-energy
particles continue to be accelerated up to hours after the initial burst.
Shortly thereafter, the Major Atmospheric Gamma Imaging Cherenkov (MAGIC)
telescopes recorded an unprecedented flux of TeV gamma-rays from
GRB~190114C~\citep{2019Natur.575..459M}, catching the early afterglow onset
mere seconds after the trigger. H.E.S.S.\ followed this with the detection of
the nearby GRB~190829A ($z = 0.0785 \pm 0.0005$)~\citep{2021Sci...372.1081H},
whose VHE spectrum challenged simple power-law expectations and extended into
the multi-TeV regime. More recently, the extraordinary ``brightest of all
time'' GRB~221009A was observed by the Large High Altitude Air Shower
Observatory (LHAASO)~\citep{2023SciA....9J2778C}, reporting photons with energies up to $\sim 13\, \mathrm{TeV}$. 
%(depending on the analysis epoch). 
These events confirmed that VHE emission probably is an intrinsic feature of several GRB afterglows.

Adding a new sample to this group of VHE bursts is
GRB~201216C. Alerted by the \textit{Swift}-BAT instrument at $T_0+20$~s, where
$T_0$ is the burst trigger time, the MAGIC Collaboration rapidly repointed its
telescopes and began stable data acquisition at
$T_0+56$~s~\citep{2024MNRAS.527.5856A}. The first 20~min of observation
revealed a definitive VHE gamma-ray signal at $6\sigma$
\citep{2024MNRAS.527.5856A}. Crucially, optical follow-ups constrained the
redshift to $z = 1.1$, making GRB~201216C the most distant cosmic object ever
detected by ground-based gamma-ray instruments. As multi-GeV and TeV
photons undergo intense attenuation via electron--positron pair production on
the extragalactic background light
(EBL)~\citep{1967PhRv..155.1404G}, reconstructing the intrinsic, unabsorbed
spectrum of GRB~201216C poses a strict test for any theoretical radiation
framework.

Classically, the multiwavelength afterglow of GRBs---including the VHE
band---has been interpreted within leptonic frameworks. In standard leptonic
models, the primary accelerated particles in the jet are electrons and
positrons~\citep{2001ApJ...548..787S, Chiang_1999}. The low-energy spectrum (from
radio to X-rays) is produced via electron synchrotron radiation, while 
VHE emission is attributed mainly to synchrotron self-Compton (SSC) upscattering of the same synchrotron photons and, in some cases, to external
inverse-Compton (EIC) scattering of ambient photons~\citep{Chiang_1999,2000ApJ...537..785D,2001ApJ...548..787S,Wang_2019,1994ApJ...421..153S,1993ApJ...416..458D}. Although leptonic models can reproduce broadband SEDs for
several VHE bursts, they face well-known limitations at the highest energies:
Klein--Nishina suppression strongly reduces the inverse-Compton
efficiency~\citep{Nakar_2009, 2025MNRAS.543.4218B}, and explaining
multi-TeV photons often requires extreme parameter choices~\citep{2019ApJ...880L..27D, 2024MNRAS.527.5856A}.

Beyond purely leptonic scenarios, VHE emission has also been
attributed to hadronic processes. Ultra-high-energy protons
co-accelerated with electrons can produce VHE synchrotron
radiation~\citep{1998ApJ...502L..13T,2010ApJ...724L.109R,2023ApJ...956...12I,2023ApJ...955...70I,Zhang_2023},
while photohadronic ($p\gamma$) interactions with afterglow
photons can generate electromagnetic cascades and high-energy
neutrinos~\citep{2020ApJ...895L..41S,2022ApJ...929...70S,2024ApJ...977..242K}.
%These approaches are physically rich but typically underconstrained
%when only a sparse VHE spectrum is available, and they often
%require many free parameters and very high proton powers.

In this work we adopt the photohadronic framework for multi-TeV emission from relativistic jets~\citep{2019ApJ...884L..17S, 2020ApJ...895L..41S}. In this scenario,
Fermi-accelerated protons interact with the ambient low-energy photons
via the $\Delta$ resonance ($p\gamma\to\Delta\to\pi^{0}\to\gamma\gamma$). After
EBL attenuation, the observed VHE spectrum is characterized essentially by a
normalization $F_0$ and a spectral index $\delta$, offering a compact and
testable description of the TeV band without a full multi-parameter hadronic
SED fit. The same formulation was originally validated on a large sample of
high-energy-peaked BL~Lacertae objects (HBLs), where $\delta$ naturally
classifies low-, high-, and very-high-emission
states~\citep{2019ApJ...884L..17S}, and was subsequently applied successfully to
previous VHE GRBs (GRB~190114C, GRB~180720B, GRB~190829A, and
GRB~221009A)~\citep{2020ApJ...895L..41S, 2022ApJ...929...70S, 2024ApJ...961..224S}.
Given the well-documented parallels between blazar jets and GRB
afterglows~\citep{2020ApJ...895L..41S,2019ApJ...884L..17S}, and the severe EBL
attenuation expected at $z=1.1$, GRB~201216C provides a particularly stringent
test of this unified picture. Here we confront the MAGIC VHE spectrum of
GRB~201216C with that framework, using three standard EBL models to assess the
robustness of the inferred parameters.

The paper is structured as follows. In Section~\ref{sec:framework}, we outline
the mathematical framework of the photohadronic model. Section~\ref{sec:results} presents the analysis of the MAGIC
data of GRB~201216C using the photohadronic model and examines its consistency with
the lower-energy SED using the available GBM and LAT constraints,
while accounting for their different observation windows. It also
discusses the energetic limitations and comparison with leptonic
alternatives.
Section~\ref{sec:conclusions} summarizes our findings and discusses the broader
implications of our model.

% =========================================================================
% SECTION 2: MATHEMATICAL FRAMEWORK
% =========================================================================
\section{Mathematical Framework}
\label{sec:framework}

To model high-energy and VHE radiation in relativistic jets, two main
theoretical frameworks are generally used: leptonic models and hadronic (or
lepto-hadronic) models~\citep{2001ApJ...548..787S, 2013ApJ...768...54B}. Below we briefly
contrast these scenarios and then present the photohadronic formulation of
~\cite{2019ApJ...884L..17S} and ~\cite{2020ApJ...895L..41S}.

\subsection{Leptonic vs.\ Hadronic Scenarios}

In leptonic models, relativistic electrons produce the lower-energy
emission (radio--X-ray) by synchrotron radiation, while the GeV--TeV component
is attributed mainly to SSC 
%(and sometimes EIC)
upscattering~\citep{2001ApJ...548..787S}. At VHE energies,
however, Klein--Nishina suppression reduces the inverse-Compton efficiency, and
reproducing multi-TeV photons often requires extreme parameter choices
(very low magnetic field, $B$ and very large electron Lorentz factor, $\gamma_e$), in tension with energy equipartition
in the blast wave~\citep{Nakar_2009,
2019ApJ...880L..27D}. Hadronic and lepto-hadronic scenarios instead allow
protons to be co-accelerated to ultra-high energies and to contribute to the
VHE band through proton synchrotron radiation and $pp$ or $p\gamma$
\textcolor{black}{cascades~\citep{1993A&A...269...67M,2003APh....18..593M,2013ApJ...768...54B,2015MNRAS.448..910C,2024ApJ...977..242K}.}

The photohadronic model adopted here \citep{2019ApJ...884L..17S} \textcolor{black}{addresses three limitations of leptonic models:}
%bypasses the limitations in the leptonic model and these are:
%main leptonic limitations in
%a compact way:
%\begin{itemize}
%    \item \textbf{
(i) Klein--Nishina non suppression: implies the $p\gamma$ cross-section
    does not drop as steeply as electron--photon scattering at high energies,
    allowing the spectrum to extend naturally into the TeV range.
%    \item \textbf{
(ii) High magnetic field: photohadronic process can operate in magnetized jet environments, where magnetic field can be high without any problem. 
    %forcing extreme
    %particle--field imbalance~\citep{2019ApJ...884L..17S}.
%    \item \textbf{
(iii) Minimal parameterization: the VHE flux is a 
    well-behaved power-law parametrized by $F_0$ and $\delta$, without stacking
    multiple speculative emission zones.
%\end{itemize}

\subsection{The Photohadronic Model}

In this framework, high-energy protons accelerated in the relativistic jet
interact via the $\Delta$-resonance with ambient low-energy target photons;
neutral-pion decay ($\pi^0\rightarrow\gamma\gamma$) then yields the observed
VHE emission~\citep{2019ApJ...884L..17S, 2020ApJ...895L..41S}. The same formulation,
%originally developed for multi-TeV flaring of HBLs and validated on a large
%sample of flaring epochs with only two free parameters ($\delta$ and $F_0$)
%\citep{2019ApJ...884L..17S}, has since been applied successfully to previous VHE
%GRBs~\citep{2020ApJ...895L..41S, 2022ApJ...929...70S, 2024ApJ...961..224S}. The
%extension from HBLs to GRB afterglows is motivated by the shared jet physics of
%both classes of sources~\citep{2010MNRAS.402..497G, 2020ApJ...895L..41S}.
originally developed for multi-TeV flaring of HBLs, where leptonic SSC is the
standard interpretation~\citep{2010MNRAS.402..497G}, and validated on a large
sample of flaring epochs with only two free parameters ($\delta$ and $F_0$)
\citep{2019ApJ...884L..17S}, has since been applied successfully to previous VHE
GRBs~\citep{2020ApJ...895L..41S, 2022ApJ...929...70S, 2024ApJ...961..224S}. 
In the photohadronic model we do not replace the radio-to-X-ray afterglow with a new numerical SED
remake. Instead the model adopts the multiwavelength synchrotron plus SSC
solution as the afterglow backbone where 
the radio-to-X-ray
emission remains electron synchrotron radiation and the MeV--GeV band is SSC;
the photohadronic process is invoked for the VHE band, where the same SSC
photons in the low energy tail region serve as the $p\gamma$ targets.

The extension from HBLs to GRB afterglows is motivated by the shared jet physics of
both classes of sources.
The model assumes a compact core-jet geometry in which protons accelerated in
an inner jet region and interact with low-energy photons, mostly SSC photons in the same inner jet environment. Transforming the commoving-frame kinematics to
the observer's frame, the $\Delta$-resonance condition given as
\citep{2019ApJ...884L..17S}
\beq
E_p\,\epsilon_\gamma \simeq 0.32\,\frac{\Gamma\,\mathcal{D}}{(1+z)^2}\,\mathrm{GeV}^2
\;\simeq\; 0.32\,\frac{\Gamma^2}{(1+z)^2}\,\mathrm{GeV}^2 .
\label{eq:threshold}
\eeq
here $E_p$ and $\epsilon_\gamma$ are the observed energies of the relativistic
proton and of the target seed photon, respectively, $\Gamma$ and
$\mathcal{D}$ are the bulk Lorentz factor and the Doppler factor (with
$\mathcal{D}\simeq\Gamma$ for GRBs and blazars), and $z$ is the redshift. The
$\Delta^+$ resonance decays into pions through
\citep{2019ApJ...884L..17S}
\beq
p + \gamma \rightarrow \Delta^+ \rightarrow
\begin{cases}
p + \pi^0 & (\text{branching ratio } 2/3),\\[2pt]
n + \pi^+ & (\text{branching ratio } 1/3).
\end{cases}
\label{eq:decay_channels}
\eeq
Neutral pions decay into VHE photons, 
%($\pi^0\rightarrow\gamma\gamma$), 
each carrying about $10\%$ of the parent proton energy, so that
\citep{2019ApJ...884L..17S}
\beq
E_\gamma \simeq 0.1\,E_p .
\label{eq:egamma_ep}
\eeq
Combining Equations~(\ref{eq:threshold}) and~(\ref{eq:egamma_ep}) gives
\beq
E_\gamma\,\epsilon_\gamma \simeq 0.032\,\frac{\Gamma\,\mathcal{D}}{(1+z)^2}\,\mathrm{GeV}^2
\;\simeq\; 0.032\,\frac{\Gamma^2}{(1+z)^2}\,\mathrm{GeV}^2 .
\label{eq:seed_photon}
\eeq
Thus, once $\Gamma$ is fixed, the seed photon energy $\epsilon_\gamma$
associated with a given observed VHE energy $E_\gamma$ can be calculated. For HBLs it is observed that $\epsilon_\gamma$ always lies in the 
the low-energy tail region of the SSC photon spectrum~\citep{2019ApJ...884L..17S}.

\subsection{VHE Gamma-Ray Flux Derivation}

The differential production rate of VHE gamma-rays from pion decay depends on
the interaction optical depth $\tau_{p\gamma}$ and the accelerated proton
distribution~\citep{2019ApJ...884L..17S}. The proton spectrum is modeled as a
Fermi-accelerated power-law,
\beq
\frac{dN_p}{dE_p} \propto E_p^{-\alpha} ,
\label{eq:proton_dist}
\eeq
with $\alpha\ge 2$, as expected from diffusive shock
acceleration~\citep{1993ApJ...416..458D}; in practice the canonical value
of the proton spectral index $\alpha=2$ is adopted. The photohadronic optical depth is proportional to the
target photon density, $n_\gamma\propto\epsilon_\gamma^{-\beta}$. Folding the
proton distribution with the target photon through the $\Delta$-resonance
cross-section yields the intrinsic VHE flux
\citep{2019ApJ...884L..17S}
\beq
F_{\gamma,\mathrm{int}}(E_\gamma) = E_\gamma^2\,\frac{dN_\gamma}{dE_\gamma}
= F_0\left(\frac{E_\gamma}{\mathrm{TeV}}\right)^{-\delta+3} ,
\label{eq:intrinsic_flux}
\eeq
where $F_0$ is fixed by the observed spectrum and
\beq
\delta = \alpha + \beta .
\label{eq:delta_index}
\eeq

It is important to emphasize that Eq.~(\ref{eq:intrinsic_flux}) is not an ad hoc phenomenological power-law
fitted in isolation to the observed VHE spectrum. It is the VHE spectrum predicted by
the $p\gamma\rightarrow\Delta$ resonance process once a Fermi accelerated proton distribution of
spectral index $\alpha$ interacts with the target SSC seed photons of spectral index $\beta$, so that
their sum gives Eq.~(\ref{eq:delta_index}). The two fit parameters
therefore have a direct microphysical meaning, but they do not by themselves
fix the energy reservoir that supplies the protons. That budget can be
inferred only after the VHE component is placed in a specified afterglow
environment.

\subsection{The Spectral Index $\delta$ and the Emission States}
\label{subsec:delta}

\textcolor{black}{
The spectral index $\delta$ encodes the dynamical state of the emitting
jet~\citep{2019ApJ...884L..17S} and lies in the range  $2.5\le\delta\le 3.0$ for HBLs. No state with $\delta<2.5$ has been found in the HBL sample; while 
fits with $\delta >3.0$ are discarded as it is found that a new subclass of HBLs called temporary extreme high-energy peaked BL Lac objects (tEHBLs) have $\delta \ge 3.1$~\citep{2020ApJ...901..132S,2021ApJ...906...91S,2021ApJ...914..120S,2022MNRAS.515.5235S,2026EPJC...86..345S}.
}

%\textcolor{magenta}{The intrinsic SED scales as Eq.~(\ref{eq:intrinsic_flux}}) With $\alpha\ge 2$ and $0\le\beta\le 1$ for the
%low-energy tail of the target spectrum, one has
%$2.5\le\delta\le 3.0$. No state with $\delta<2.5$ has been found in the HBL sample; while 
%fits with $\delta >3.0$ are discarded as it is found that a new subclass of HBLs called temporary extreme high-energy peaked BL Lac objects (tEHBLs) have $\delta > 3.1$ \textcolor{magenta}{wich falls faster}\citep{2020ApJ...901..132S,2021ApJ...906...91S,2021ApJ...914..120S,2022MNRAS.515.5235S,2026EPJC...86..345S}.
%\sout{The intrinsic SED scales as
%$F_{\gamma,\mathrm{int}}\propto E_\gamma^{-\delta+3}$ and falls faster.}

\textcolor{black}{Analyzing 42 flaring epochs from 23 HBLs, \citet{2019ApJ...884L..17S} showed that
$\delta$ sorts the multi-TeV spectra into three emission states:
%\begin{itemize}
%    \item \textbf{
(1) Low-emission state ($\delta=3.0$), flat intrinsic VHE SED
    ($F_{\gamma,\mathrm{int}}\propto E_\gamma^{0}$) corresponds to quiescent baseline.
(2) High-emission state ($2.6<\delta<3.0$), mildly rising SED, $F_{\gamma,\mathrm{int}}\propto E_\gamma^{\eta}$ with $0<\eta<0.4$.
(3) Very-high-emission state ($2.5\le\delta\le 2.6$), hardest
    VHE SED with $0.4\le\eta\le 0.5$.
%\end{itemize}
In that sample, roughly $48\%$ of the flaring epochs are low-state, $38\%$ are high-state,
and $14\%$ are very-high-state. This classification carries over to GRB afterglows
and provides the yardstick for interpreting $\delta$ in
GRB~201216C.
}
%(Section~\ref{sec:results}).

\subsection{EBL Attenuation and Observed Flux}

At $z=1.1$, VHE photons are strongly attenuated by pair production on the EBL.
The observed flux is
\beq
F_{\gamma,\mathrm{obs}}(E_\gamma) = F_{\gamma,\mathrm{int}}(E_\gamma)\,
e^{-\tau_{\gamma\gamma}(E_\gamma, z)} ,
\label{eq:observed_flux}
\eeq
with $\tau_{\gamma\gamma}$ the optical depth for lepton pair production taken from standard EBL
models~\citep{2008A&A...487..837F, 2011MNRAS.410.2556D, 2012MNRAS.422.3189G}.
Combining Eq.~(\ref{eq:intrinsic_flux}) and~(\ref{eq:observed_flux})
gives the fitting formula
\beq
F_{\gamma,\mathrm{obs}}(E_\gamma) = F_0\left(\frac{E_\gamma}{\mathrm{TeV}}\right)^{-\delta+3}
e^{-\tau_{\gamma\gamma}(E_\gamma, z)} ,
\label{eq:final_fit}
\eeq
controlled solely by the normalization factor $F_0$ and the spectral index $\delta$.

%=========================================================================
% SECTION 3: RESULTS AND DISCUSSION
% =========================================================================
\section{Results and Discussion}
\label{sec:results}

\begin{figure}[t]
\centering
\includegraphics[width=\columnwidth]{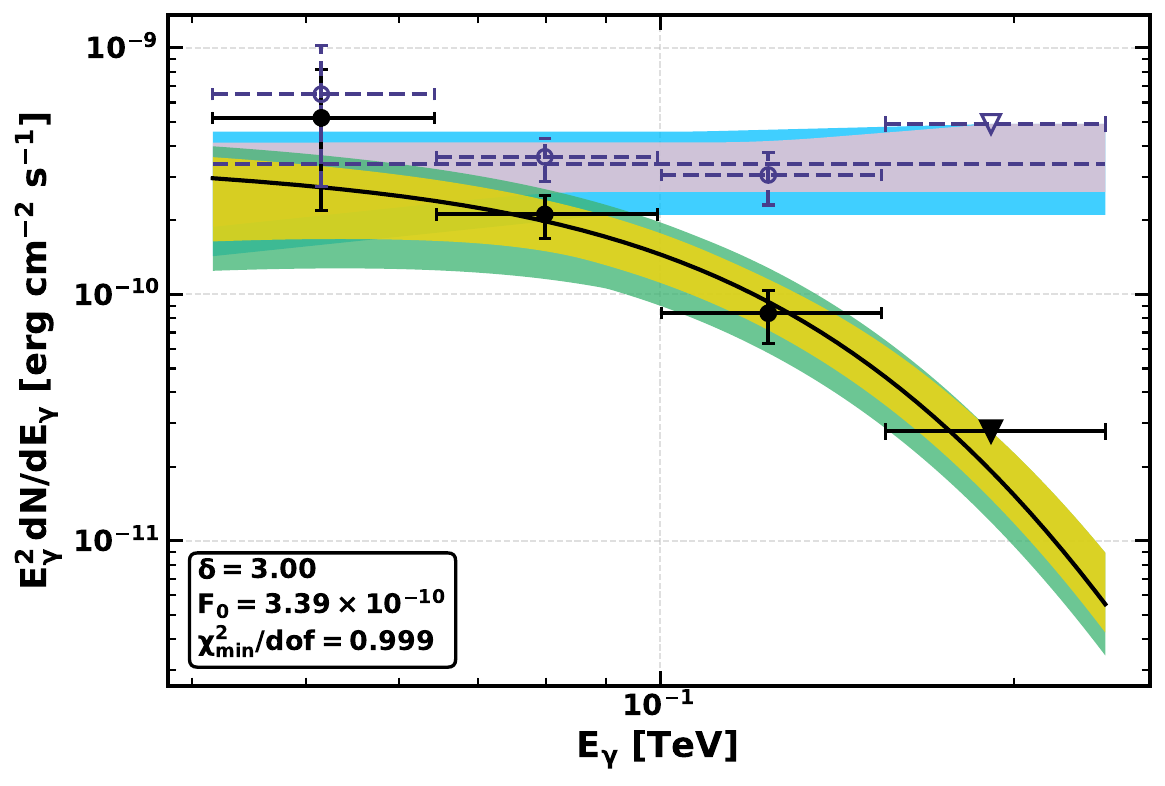}
\caption{Photohadronic fit to the VHE gamma-ray spectrum of GRB 201216C observed by the
MAGIC telescopes~\citep{2024MNRAS.527.5856A}, using the EBL model of \citet{2011MNRAS.410.2556D}.
Filled circles show the observed (EBL-absorbed) MAGIC detections with energy and flux uncertainties;
open circles are the corresponding \textcolor{black}{EBL de-absorbed} (intrinsic) fluxes; the downward triangle is the
upper limit at the highest energy bin (not included in the fit). The solid curve is the best-fit
absorbed photohadronic flux and the dashed curve is the intrinsic (unabsorbed) flux. Shaded regions
indicate the \textcolor{black}{1$\sigma$ and 2$\sigma$} confidence bands (yellow and green (attenuated flux);  pink and blue (de-absorbed flux), respectively). The inset reports the best-fit
parameters $\delta = 3.0$, $F_0 = 3.39\times10^{-10}\,\mathrm{erg\,cm^{-2}\,s^{-1}}$, and
$\chi^2/\mathrm{dof} = 0.99$ with $\mathrm{dof} = 1$ (three data points and two free parameters).}
\label{fig:dominguez}
\end{figure}

\begin{figure}[t]
\centering
\includegraphics[width=\columnwidth]{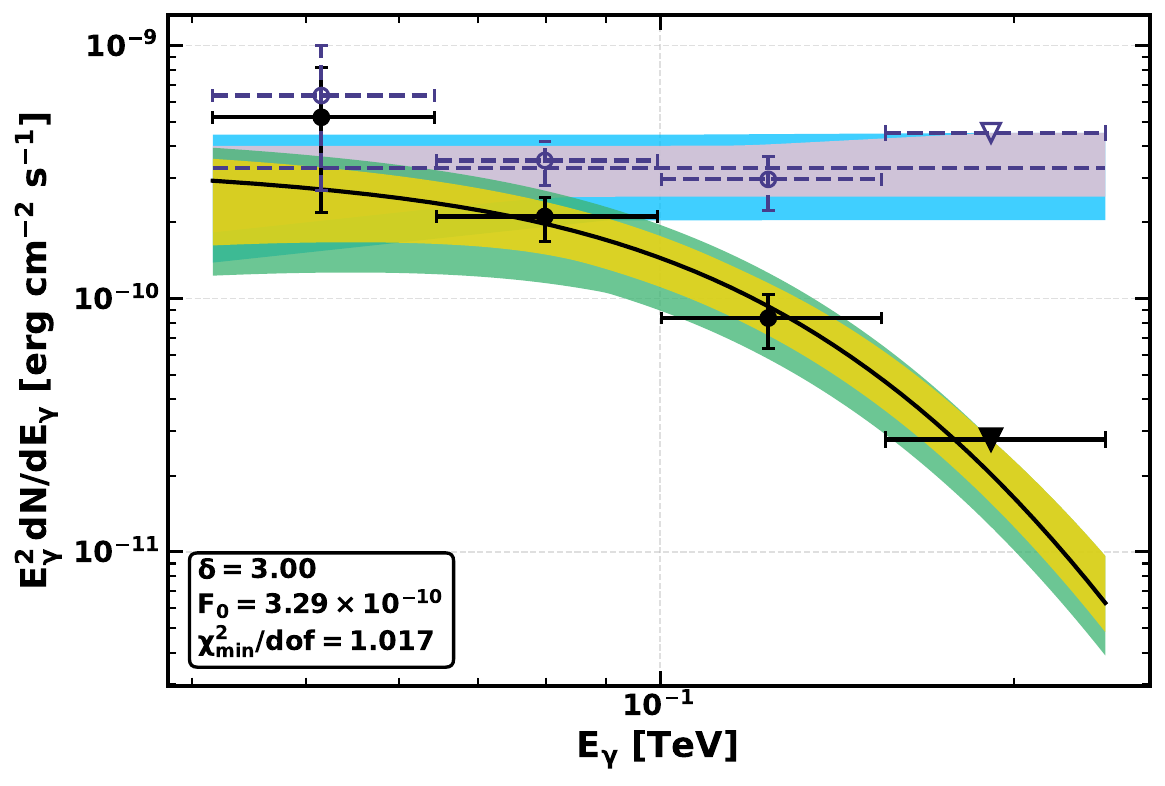}
\caption{Same as Figure~\ref{fig:dominguez}, but using the EBL model of
\citet{2008A&A...487..837F}.}
\label{fig:franceschini}
\end{figure}

\begin{figure}[ht]
\centering
\includegraphics[width=\columnwidth]{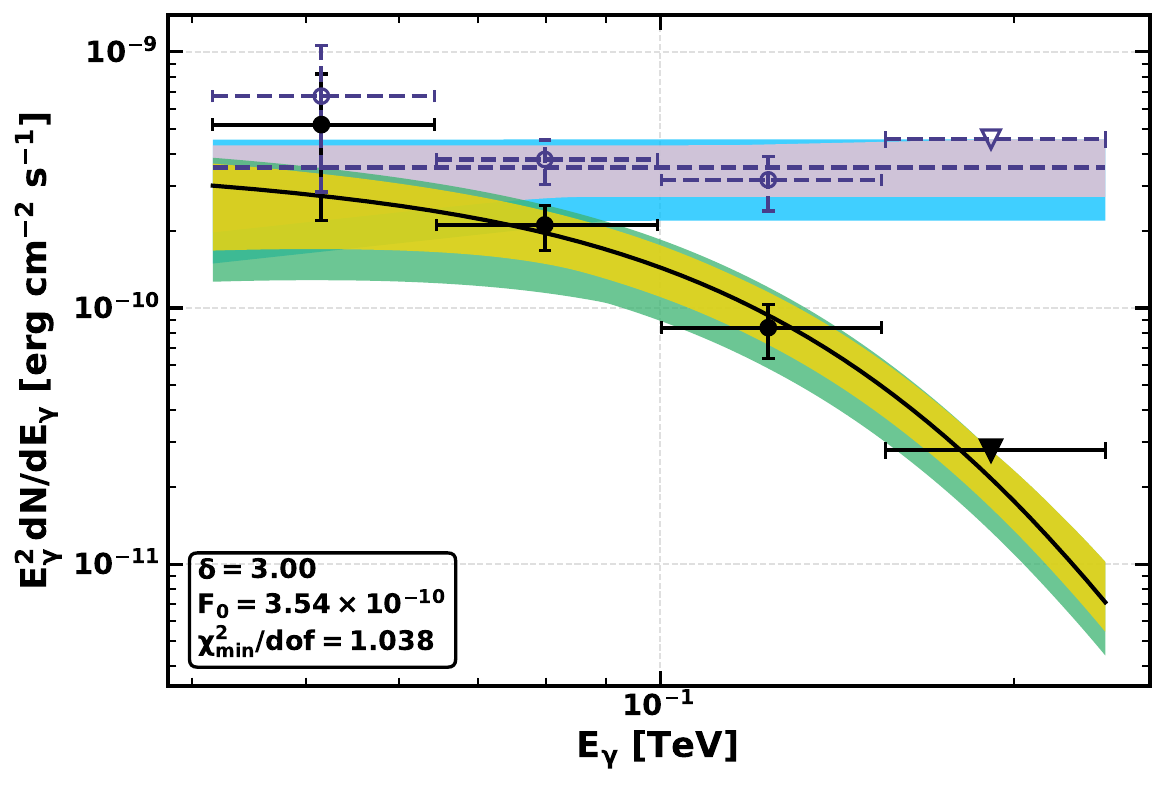}
\caption{Same as Figure~\ref{fig:dominguez}, but using the EBL model of \citet{2012MNRAS.422.3189G}.}
\label{fig:gilmore}
\end{figure}

We have implemented the photohadronic model of ~\cite{2019ApJ...884L..17S} to
fit and analyze the VHE gamma-ray spectrum of GRB 201216C ($z=1.1$) observed by the MAGIC telescope
\citep{2024MNRAS.527.5856A}. Since TeV photons originating from cosmological distances undergo
severe attenuation via pair production on the diffuse radiation background, the selection of an
appropriate EBL correction scheme is paramount. To minimize systematic model dependence and test the
consistency of our hadronic framework, we evaluate the observed spectrum using three widely
recognized EBL parameterizations: the empirical model of \citet{2011MNRAS.410.2556D}, the model of
\citet{2008A&A...487..837F}, and the semi-analytical, forward-evolutionary model of
\citet{2012MNRAS.422.3189G}. The corresponding photohadronic fits are shown in
Figures~\ref{fig:dominguez}--\ref{fig:gilmore}.

\subsection{Spectral Fitting, Best-Fit Parameters, and Confidence Intervals}
\label{subsec:spectral_fit}

In the photohadronic model we determine the parameters $\delta$ and $F_0$ by minimizing a $\chi^2$ statistic
constructed from the observed VHE spectrum of GRB 201216C in the energy range $0.04\, \mathrm{TeV}
\lesssim E_{\gamma} \lesssim 0.24\, \mathrm{TeV}
$ as shown in Figures~\ref{fig:dominguez}--\ref{fig:gilmore}. However, for our analysis we exclude the upper limit at $E_{\gamma} \sim 191~\mathrm{GeV}$. For each energy \textcolor{black}{bin}, we use the central measured
energy and include in the fit only the asymmetric flux uncertainties (lower
and upper bounds on $E_\gamma^2\,dN_\gamma/dE_\gamma$ reported by MAGIC)~\citep{Barlow:2003asy}. The
energy error bars are displayed in the figures for completeness, but they are
not propagated into the statistical analysis.
With only three data points as shown in Figures~\ref{fig:dominguez}--\ref{fig:gilmore}, the constraints are driven primarily by the flux
uncertainties. In addition, explicit tests of energy-error propagation through
an effective variance show that, within the physically motivated interval
$2.5 \le \delta \le 3.0$, the best-fit values of $\delta$ and $F_0$ and the
resulting physical interpretation remain essentially unchanged.
The main effect
is a statistical inflation of effective uncertainties and a lower
$\chi^2/\mathrm{dof}$, without altering the photohadronic conclusion.
Accordingly, we adopt the flux-only $\chi^2$ definition throughout this
analysis. Applying this procedure to the three EBL prescriptions, we obtain excellent
fits in all cases and the optimization converges to $\delta = 3.0$ as shown in Figures~\ref{fig:dominguez}, ~\ref{fig:franceschini} and \ref{fig:gilmore}. %For the best to different EBL models we get 
\textcolor{black}{For the best fits with the different EBL models we obtain}
$F_0=3.39\times10^{-10}\,\mathrm{erg\,cm^{-2}\,s^{-1}}$ and $\chi^2/\mathrm{dof}=0.999$ for ~\cite{2011MNRAS.410.2556D}, $F_0=3.29\times10^{-10}\,\mathrm{erg\,cm^{-2}\,s^{-1}}$ and $\chi^2/\mathrm{dof}=1.017$ for
~\cite{2008A&A...487..837F} and $F_0=3.54\times10^{-10}\,\mathrm{erg\,cm^{-2}\,s^{-1}}$ and $\chi^2/\mathrm{dof}=1.038$ for ~\cite{2012MNRAS.422.3189G} respectively. 
%These are also shown in Figures~\ref{fig:dominguez}, ~\ref{fig:franceschini} and \ref{fig:gilmore}.
%\textcolor{red}{ Dom\'inguez and Franceschini models (Figures~\ref{fig:dominguez}
%and~\ref{fig:franceschini}) and $\delta = 2.9$ for the Gilmore model
%(Figure~\ref{fig:gilmore})}, \textcolor{magenta}{with $\chi^2/\mathrm{dof} = 0.999$, $1.017$, and
%$1.038$, respectively. The corresponding normalizations are
% $F_0 = 3.39\times10^{-10}$, $3.29\times10^{-10}$, and
%$3.54\times10^{-10}\,\mathrm{erg\,cm^{-2}\,s^{-1}}$}. 

Within the unified
photohadronic scenario, $\delta = 3.0$ corresponds to the low-emission state of the jet (Section~\ref{subsec:delta}), indicating that the VHE afterglow of GRB~201216C is
consistent with a steady low-emission regime, as found for other VHE
bursts analyzed within the same framework
\citep{2020ApJ...895L..41S, 2022ApJ...929...70S}. Because the fit uses three data points (excluding upper limit) and two free parameters ($F_0$ and $\delta$), the number of
degrees of freedom is $\mathrm{dof}=1$. 
%For readability, the figure legends have been omitted;
%the symbol coding is described in the caption of Figure~\ref{fig:dominguez} and applies equally
%to Figures~\ref{fig:franceschini} and~\ref{fig:gilmore}.
To quantify statistical robustness, we computed $1\sigma$ and
$2\sigma$ confidence bands in the $(\delta,F_0)$ parameter space using
$\Delta\chi^2 = 2.30$ and $5.99$. 
%The shaded bands and best-fit curves are evaluated
%over the energy interval spanned by the fitted detections and their energy
%uncertainties, approximately \textcolor{olive}{$40$--$240$~GeV}(the model is calculated in $40$), rather than over the full
%horizontal plotting range. 
The shaded bands and best-fit curves are evaluated over the energy
interval spanned by the fitted detections and their energy
uncertainties, $\approx 40$--$155$~GeV. They are extended to
$\approx 155$--$240$~GeV only for completeness, covering the
upper-limit bin, rather than over the full horizontal plotting range.
Within this interval, the three EBL models remain
highly compatible: the $1\sigma$ and $2\sigma$ bands overlap
substantially, indicating that the inferred spectral shape is robust against
reasonable variations in the assumed extragalactic background. The upper limit at $E_{\gamma}\sim 191$~GeV remains consistent with all three absorbed model curves but does not further constrain
$\delta$ or $F_0$ because it is not included in the $\chi^2$ analysis.

\subsection{Intrinsic VHE flux and proton budget}
\label{subsec:intrinsic_vhe_flux}
The isotropic-equivalent energy is a source-frame budget. At $z=1.1$ the
observed MAGIC flux is strongly EBL-attenuated,
and it should be computed from the intrinsic flux of Eq.~(\ref{eq:intrinsic_flux}). The propagating VHE photons absorbed by EBL to produce $e^-e^+$ pairs were still produced in the jet. Thus using $F_{\gamma,\mathrm{obs}}$ would under estimate the source energy and would be inconsistent with the prompt
$E_{\gamma,\mathrm{iso}}$, for which $\tau_{\gamma\gamma}\approx 0$. In the energy range
$0.04$--$0.24\,\mathrm{TeV}$ the integrated intrinsic flux is 
$F_{\gamma}^{\mathrm{in}}\simeq 5.89\times 10^{-10}\,\mathrm{erg\,cm^{-2}\,s^{-1}}$
and the intrinsic integrated luminosity is
$L_{\gamma}^{\mathrm{in}}\simeq 4.14\times 10^{48}\,\mathrm{erg\,s^{-1}}$.
The observer-frame time window for VHE observation is $\Delta t_{\mathrm{obs}}=20\,\mathrm{min}$;
the corresponding rest-frame duration is
$\Delta t =\Delta t_{\mathrm{obs}}/{(1+z})
\simeq 570\,\mathrm{s}$.
The source-frame isotropic VHE energy is therefore
\beq
E_{\mathrm{VHE,iso}}
= L_{\gamma}^{\mathrm{in}}\,\Delta t
\simeq 2.37\times 10^{51}\,\mathrm{erg}.
\label{eq:eiso_vhe_rest}
\eeq
According to \cite{2024MNRAS.527.5856A}, the equivalent isotropic energy in the $20\text{--}10000\, \mathrm{keV}$ range of GRB 201216C is $E_{\gamma,\mathrm{iso}} = 6.2 \times 10^{53}\, \mathrm{erg}$ and the ratio is 
$E_{\mathrm{VHE, iso}}/E_{\gamma,\mathrm{iso}}\simeq 3.8\times 10^{-3}$. 
Hadronic channels are radiatively inefficient because only a fraction of the
proton energy is transferred to $\pi^0\to\gamma\gamma$. Near the
$\Delta$ resonance the pion carries $\sim 20\%$ of the parent proton
energy and the $\pi^0$ branching ratio is $2/3$. This gives proton luminosity,
\beq
L_p \simeq \frac{3\times 5}{2}\frac{1}{\tau_{p\gamma}}\,L_{\gamma}^{\mathrm{in}},
\label{eq:Lp}
\eeq
where $\tau_{p\gamma}$ is the optical depth for the $\Delta$ resonance process. The corresponding isotropic proton energy in the MAGIC window is
$E_{p,\mathrm{iso}}=L_p\,\Delta t$. 
%Table~\ref{tab:energetics} lists the implied budget for a representative range of $\tau_{p\gamma}$.
For a mild optical depth $\tau_{p\gamma}\sim 0.1$--$0.2$, we get
$E_{p,\mathrm{iso}}\sim (0.9$--$1.8)\times 10^{53}\,\mathrm{erg}$, i.e.\
only $\sim 14\%$--$28\%$ of the prompt
$E_{\mathrm{iso},\gamma}$.
%and a comparable fraction of the blast-wave
%kinetic energy $E_{\mathrm{k,iso}}\simeq 4\times 10^{53}\,\mathrm{erg}$.
The radiation efficiency
$\eta_{p\gamma}\equiv L_{\gamma}^{\mathrm{in}}/L_p=\tau_{p\gamma}/7.5$
is indeed low ($\eta_{p\gamma}\simeq 1.3\%$ for $\tau_{p\gamma}=0.1$), as
is typical of hadronic models. %but the \emph{absolute} energy demand is not extreme. 
%An uncomfortably large proton budget, $E_{p,\mathrm{iso}}\gtrsim E_{\mathrm{iso},\gamma}$, appears only for $\tau_{p\gamma}\ll 0.01$.
A compact inner jet region populated by the SSC tail can sustain $\tau_{p\gamma}\sim n_\gamma'\,\sigma_{p\gamma}\,R'$ of order
$0.1$--$0.2$, near the $\Delta$ resonance~\citep{Sahu:2019flaring}, without invoking a
super-Eddington proton power.
% A compact inner-jet zone illuminated by the dense SSC tail of the MAGIC afterglow can sustain $\tau_{p\gamma}\sim n_\gamma'\,\sigma_{p\gamma}\,R'$ of order $0.1$--$0.2$, with $\sigma_{p\gamma}\simeq 5\times 10^{-28}\,\mathrm{cm}^{2}$ near the $\Delta$ resonance~\citep{Sahu:2019flaring}, without invoking a super-Eddington proton power. Beaming with $\theta_{\mathrm{j}}\simeq 1^{\circ}$ reduces the true energies by $\theta_{\mathrm{j}}^{2}/2\sim 1.5\times 10^{-4}$ relative to the isotropic values, but leaves the ratios $E_{p}/E_{\mathrm{iso},\gamma}$ and $E_{p}/E_{\mathrm{k}}$ unchanged.
 
%Assuming that the highest energy observed photon with $E_{\gamma}\sim 240$ GeV is produced from the interaction of 2.4 TeV proton with the SSC seed photon of energy $\epsilon_{\gamma}\sim 100$ MeV, the bulk Lorentz factor is estimated to be $\Gamma\sim 58$.

%Considering a minimum energy of $0.041 \text{ TeV}$ and a maximum detected energy of $0.24 \text{ TeV}$, and using \cite{2011MNRAS.410.2556D} , we obtained an integrated flux of $2.57 \times 10^{-10} \text{ erg cm}^{-2} \text{s}^{-1}$ and a luminosity of $1.81 \times 10^{48} \text{ erg s}^{-1}$.  In comparison, for our 20-minute observation window, we measured an energy of $2.172 \times 10^{51} \text{ erg}$.

%%%%%%%%%%%%%%%%%%%%%%%%%%%%%%%%%%%%%%%%%%%%%
%%%%%%%%%%%%%%%%%%%%%%%%%%%%%%%%%%%%%%%%%%%%%
%%%%%%%%%%%%%%%%%%%%%%%%%%%%%%%%%%%%%%%%%%%%%
%%%%%%%%%%%%%%%%%%%%%%%%%%%%%%%%%%%%%%%%%%%%%

\subsection{Consistency of VHE with Lower-energy SED}
\label{subsec:cubic_broadband}
We include the lower-energy SED to examine whether the SSC target
spectrum required by the VHE photohadronic interpretation is compatible
with the available GBM and LAT constraints. To specify the observation
windows consistently, we measure all times from the
Swift--BAT trigger, $T_0$ (2020 December 16, 23:07:31 UT;
\cite{2020GCN.29061....1B}).
MAGIC observes from $T_0+56$ to $T_0+1224\,\mathrm{s}$
\citep{2024MNRAS.527.5856A}; BAT here
identifies the reference clock, not the instrument making the MAGIC
measurement. GBM detected the burst~\citep{2020GCN.29073....1M};
our usable overlap interval, selected from the archived GBM CSPEC
data from the \href{https://heasarc.gsfc.nasa.gov/FTP/fermi/data/gbm/bursts/2020/bn201216963/current/}{HEASARC archive} (trigger bn201216963),
covers only the early part,
$T_0+56.703$--$363.908\,\mathrm{s}$, selected to avoid proximity to
the Earth's limb before occultation. LAT observes the position later,
at approximately $T_0+3494.75$--$5494.75\,\mathrm{s}$
\citep{2020GCN.29076....1B}.
The LAT circular quotes $3500$--$5500\,\mathrm{s}$ after the GBM
trigger~\citep{2020GCN.29073....1M}, which occurred
$5.25\,\mathrm{s}$ before $T_0$; subtracting
$5.25\,\mathrm{s}$ expresses that same window on our BAT-reference
clock. Thus no complete simultaneous GBM/LAT coverage of the MAGIC
spectrum is available. Combining these windows assumes a common
spectral normalization and provides only a conditional consistency test.

To estimate a GBM source-flux bound, we first use observations outside
the selected source interval to estimate the detector background
expected during that interval. This allows us to constrain how much
of the recorded signal could come from the GRB. We perform the
calculation separately for the four photon-energy bins
$10$--$30$, $30$--$100$, $100$--$300$ and
$300$--$1000\,\mathrm{keV}$. In each bin, we assume an $E^{-2}$
photon spectrum and convert it to predicted counts using the detector
response \citep{Poolakkil_2021}.
%(forward folding; see 
We estimate its allowed flux in a Gaussian count-rate approximation,
allowing the fitted background to adjust. 
%The importance of background
%uncertainty is also discussed by \citet[Section~2.2]{Poolakkil_2021};
%the fixed $E^{-2}$ template and approximate upper-bound calculation
%are choices of our analysis, not results reported in that catalog. 
We repeat the calculation with three
alternative descriptions of the background variation and retain the
largest flux bound in each bin, avoiding an overly restrictive result
from one background assumption. These remain preliminary bounds:
this comparison does not establish systematic $95\%$ confidence coverage.
For LAT, we instead
use the published $95\%$ upper limit of
$3.0\times10^{-10}\,\mathrm{erg\,cm^{-2}\,s^{-1}}$ over $0.1$--$1\,\mathrm{GeV}$ for photon
index $-2.0$~\citep{2020GCN.29076....1B}. Dividing this single limit
between the $0.1$--$0.316$ and $0.316$--$1\,\mathrm{GeV}$ bins
used to constrain the SSC emission assumes that same spectrum; these
partitions are not independent bin limits. The model's integrated energy flux in each
band is compared with its bound.
%; the arrows are not detections through which the curve must pass.

We use $F_{j,\mathrm{int}}(E)=E^2dN_j/dE$ for the intrinsic
SED of component $j$, 
%in $\mathrm{erg\,cm^{-2}\,s^{-1}}$, 
consistently with
$F_{\gamma,\mathrm{int}}$ for VHE emission; $E$ denotes observed-frame
photon energy and equals $E_\gamma$ in the VHE band. We use a
cutoff power-law (CPL),
$F_{\mathrm{CPL,int}}(E)=C(E/10^{-4}\,\mathrm{GeV})^s
\exp(-E/E_c)$, to fit the GBM-limited residual prompt-like
hump \citep{1993ApJ...413..281B,Poolakkil_2021}.
The photohadronic relation $\delta=\alpha+\beta$, with $\delta=3.0$ and
$\alpha=2.0$, requires a target-photon SED slope $\beta=1.0$.
Identifying these photons with the low-energy SSC branch motivates
$F_{\mathrm{low,int}}(E)=\phi_0(E/50\,\mathrm{MeV})^{\beta}$, adopted here over
$1$--$100\,\mathrm{MeV}$ as an additional range assumption. 
These photons are responsible for the production of VHE gamma-rays through $p\gamma$ interaction. By assuming that the highest energy observed photon of energy $E_\gamma\simeq 155$ GeV is produced by interaction of protons with the seed photons in the energy range $20\, \mathrm{MeV}\lesssim \epsilon_\gamma \,\lesssim 100\, \mathrm{MeV}$, then from Eq. (\ref{eq:seed_photon}) the bulk Lorentz factor $\Gamma$ will be in the range $21\lesssim \Gamma\lesssim 46$.
To represent the higher-energy SSC contribution, we use a local
power-law approximation: inverse-Compton scattering of synchrotron
photons by nonthermal electrons produces an SSC spectrum with
a power-law given as $N_e(\gamma_e)\propto \gamma _e ^{-p_1}$~\citep{2001ApJ...548..787S,Gao_2013},
where $p_1$ is the electron spectral index for the uncooled
electrons and $\gamma_e$ is the electron Lorentz factor.
On the slow-cooling Thomson segment between the SSC injection and
cooling breaks, $F_\nu\propto\nu^{-(p_1-1)/2}$, so the SED obeys
$F_{\mathrm{SSC,int}}=\nu F_\nu\propto E^{(3-p_1)/2}$, apart from logarithmic
corrections~\citep{2001ApJ...548..787S,Gao_2013}. We therefore adopt
$F_{\mathrm{SSC,int}}(E)=A(E/10\,\mathrm{GeV})^a$ with $a=(3-p_1)/2$;
interpreting the fitted slope as an electron index assumes that this
spectral regime applies over the modeled SSC band. The low-energy branch
joins this approximation over $0.1$--$0.316\,\mathrm{GeV}$, subject
to the LAT partitions. The SSC branch then connects to the flat
intrinsic photohadronic spectrum $F_{\gamma,\mathrm{int}}$ over
$10$--$40\,\mathrm{GeV}$ through the
original cubic interpolation, which smoothly joins the SSC and the photohadronic branches.

\begin{figure*}[t]
\centering
\includegraphics[width=\textwidth]{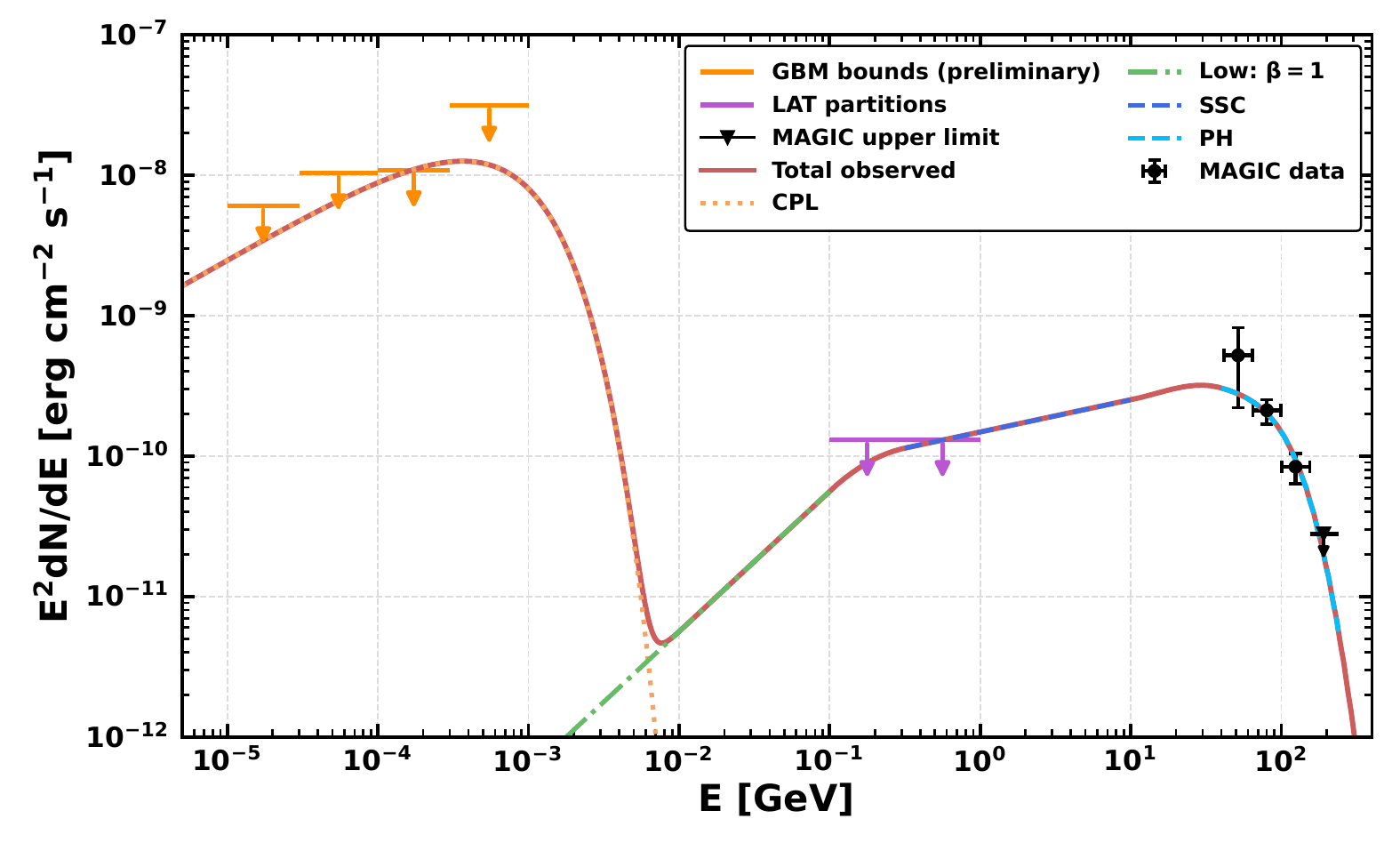}
\caption{Multi-wavelength
illustration of different branches of radiation. Dark-orange arrows are preliminary GBM bounds for
$T_0+56.703$--$363.908$ s; medium-orchid arrows partition the published LAT
limit for approximately $T_0+3494.75$--$5494.75$ s. Black points are
MAGIC detections from $T_0+56$--$1224$ s. Here $T_0$ is the
Swift--BAT trigger, the common time reference. Solid Indian red is the total observed SED, sandy-brown dotted is CPL, light green is the low-energy branch, blue dashed is the higher-energy
SSC branch, and the deep-sky-blue dashed VHE curve is the photohadronic (PH) fit using the EBL model of \cite{2011MNRAS.410.2556D}.
%Arrow heights are band flux divided by logarithmic bin width. 
The different time windows,
preliminary GBM backgrounds and correlated LAT partitions make this
a conditional consistency test, not a simultaneous broadband fit.}
\label{fig:cubic_broadband}
\end{figure*}

The total intrinsic SED is
$F_{\mathrm{tot,int}}=F_{\mathrm{CPL,int}}+F_{\mathrm{joined,int}}$,
where the joined term uses the low, SSC and photohadronic branches in their
respective energy ranges, including the two transitions. To compare with observations, we account for the loss of VHE photons
during propagation through the EBL:
$F_{\mathrm{tot,obs}}(E)=F_{\mathrm{tot,int}}(E)
\exp[-\tau_{\gamma\gamma}(E,z)]$. This attenuation is negligible in
the GBM and LAT bands considered here. Each upper limit constrains
the total energy flux across its full energy bin, so we integrate the
predicted observed SED over that bin,
$\int_{E_{\mathrm{low}}}^{E_{\mathrm{high}}}
F_{\mathrm{tot,obs}}(E)\,dE/E$, and require the result to remain below
the quoted bound. 
%Comparing only the curve's height at the bin center would not test that total flux. 
Here $C$ sets the CPL scale, $A$ is the intrinsic SSC
SED at $10\,\mathrm{GeV}$, and $\phi_0$ is the low-branch
intrinsic SED at the reference energy $50\,\mathrm{MeV}$.
Figure~\ref{fig:cubic_broadband} shows the resulting envelope with
$C=1.05\times10^{-8}\,\mathrm{erg\,cm^{-2}\,s^{-1}}$, $s=0.62$, $E_c=590.14\,\mathrm{keV}$,
$\phi_0=2.82\times10^{-11}\,\mathrm{erg\,cm^{-2}\,s^{-1}}$, $p_1=2.55\, (a=0.23)$, and
$A=2.48\times10^{-10}\,\mathrm{erg\,cm^{-2}\,s^{-1}}$; the CPL peak is around
$0.37\,\mathrm{MeV}$. The similar VHE results motivate the use of the Dom\'inguez EBL model 
with $\delta=3.0$ and $F_0=3.39\times10^{-10}\,\mathrm{erg\,cm^{-2}\,s^{-1}}$ as representative for the lower-energy consistency test, without repeating for the other EBL models. 

%Its assumed temporal normalization, spectral connections and LAT
%partitions allow a consistency illustration, but do not determine a
%unique broadband fit or the photohadronic efficiency and proton budget.

%%%%%%%%%%%%%%%%%%%%%%%%%%%%%%%%%%%%%%%%%%%%%
%%%%%%%%%%%%%%%%%%%%%%%%%%%%%%%%%%%%%%%%%%%%%
%%%%%%%%%%%%%%%%%%%%%%%%%%%%%%%%%%%%%%%%%%%%%

\subsection{Comparison with Leptonic Alternatives}
\label{subsec:comparison}

It is instructive to contrast the photohadronic fit obtained here with the
leptonic modeling of GRB 201216C. In the discovery paper, the MAGIC Collaboration modeled the
emission, together with the multi-wavelength data, within a synchrotron and SSC scenario
and found that a \emph{wind-like} circum-burst medium is strongly favored, with model parameters
similar to those of other VHE-detected GRBs~\citep{2024MNRAS.527.5856A}. A complementary
two-component jet SSC interpretation was proposed by \citet{2023JHEAp..37...51S}, and time-dependent
numerical afterglow models have been used to follow the VHE evolution of distant bursts
\citep{Huang_2022}.
Leptonic SSC interpretations of VHE afterglows have been widely explored
\citep{2001ApJ...548..787S, 2019ApJ...883..162F, Wang_2019, 2019ApJ...880L..27D}, including a recent
multiwavelength SSC analysis of the VHE-GRB population that also models GRB~201216C
\citep{2025MNRAS.543.4218B}. These leptonic frameworks provide reasonable multi-wavelength fits, but
they do so at a considerable cost in complexity: reproducing sub-TeV emission from a redshift as high
as $z = 1.1$ drives the electron population into the extreme Klein--Nishina regime, where the
inverse-Compton cross-section is strongly \textcolor{black}{suppressed~\citep{Nakar_2009,2025MNRAS.543.4218B}}. 

\textcolor{black}{Thus, to compensate it, the leptonic scenario must fine-tuned its parameters.
To fit the SED of GRB 201216C using SSC 
which includes a wind-like circum-burst medium \citep{2024MNRAS.527.5856A}, a sub-equipartition magnetic energy fraction
$\epsilon_B \simeq 2.5\times10^{-3}$ (corresponding to comoving fields
$B' \sim 0.1-1\,\textrm{G}$), large electron Lorentz factors
($\gamma_e \gtrsim 10^5$), and a bulk Lorentz factor $\Gamma_0 \simeq 180$ are needed. This is still in tension with the
standard shock-equipartition expectations
~\citep{2019ApJ...880L..27D, 2024MNRAS.527.5856A}}.
However, by routing the VHE emission through the $p\gamma$ channel via the $\Delta$-resonance, the
photohadronic model circumvents these limitations entirely \textcolor{black}{and the observed flux can be well described by the normalization $F_0$
and the spectral index $\delta$ compared to a large set of parameters as in the case of leptonic models.} Moreover,
the value $\delta = 3.0$ obtained for GRB 201216C is identical, within uncertainties, to that
found for earlier VHE bursts, so the model yields a consistent physical picture across the VHE-GRB
population without source-by-source retuning. This economy of assumptions, combined with the
uniformity of the results across three independent EBL models, is the principal advantage of the
photohadronic interpretation over its leptonic counterparts. Our CPL plus joined low/SSC/photohadronic (PH) construction is not a replacement for that dynamical
model. Agreement with upper limits provides a conditional consistency
check; it does not identify a unique mechanism or establish the
particle densities needed for a hadronic energy budget. The partial GBM coverage, preliminary background bounds, correlated
LAT template partitions, mismatch between LAT and MAGIC, and assumed additive CPL
component must therefore be retained when interpreting
Figure~\ref{fig:cubic_broadband}.
Photohadronic interactions also produce
charged pions and thus high-energy neutrinos, linking VHE gamma-ray modeling to multimessenger
constraints \citep{1997PhRvL..78.2292W, 2022ApJ...941L..10M}. Complementary hadronic channels, such as
proton synchrotron, have likewise been discussed for VHE GRB emission \citep{2023ApJ...955...70I}.

%%%%%%%%%%%%%%%%%%%%%%%%%%%%%%%%%%%%%%%%%%%%%%%%
%%%%%%%%%%%%%%%%%%%%%%%%%%%%%%%%%%%%%%%%%%%%%%%%

%=========================================================================
% SECTION 4: CONCLUSIONS
% =========================================================================
\section{Conclusions}
\label{sec:conclusions}

\textcolor{black}{We have applied the photohadronic model~\citep{2019ApJ...884L..17S,2020ApJ...895L..41S} to the MAGIC} VHE spectrum of
GRB~201216C at $z=1.1$, currently the most distant source detected in the
sub-TeV band by ground-based
IACTs~\citep{2024MNRAS.527.5856A}. To limit EBL-related systematics, we
fitted the data with three independent EBL prescriptions
\citep{2011MNRAS.410.2556D, 2008A&A...487..837F, 2012MNRAS.422.3189G}. In all
cases, the model describes the MAGIC detections well
($\chi^2/\mathrm{dof}=0.999$, $1.017$, and $1.038$), which converge to
$\delta= 3.0$.
Within the photohadronic classification, this index corresponds to a
low-emission (baseline) jet state~\citep{2019ApJ...884L..17S}.

These results place GRB~201216C in a consistent sample of VHE bursts
previously interpreted with the same framework (GRB~190114C, GRB~180720B,
GRB~190829A, and GRB~221009A). Leptonic SSC analyses of this event favor a
wind-like medium and specific parameter choices
\citep{2024MNRAS.527.5856A, 2023JHEAp..37...51S, Huang_2022}, but they
remain comparatively parameter-rich and face the usual high-energy
limitations discussed above. By contrast, the photohadronic description
accounts for the VHE spectrum with only $F_0$ and $\delta$, and yields a
uniform physical picture across the VHE-GRB population.

Our multi-wavelength construction examines whether the low-energy SSC
target spectrum required by the photohadronic interpretation can respect the
available GBM and LAT bounds. For $\alpha=2.0$, the VHE index
requires $\beta=1.0$; an assumed rising low-energy SSC branch is
therefore connected smoothly to higher-energy SSC and then to PH,
with an additive, GBM-limited CPL hump.  
Thus the agreement with upper limits provides a conditional consistency
check for all branches of the SED  using the available GBM and LAT
constraints and their different observation windows.

Together with earlier application of photohadronic model to HBLs and VHE GRBs, the present fit
supports $p\gamma$ interactions as a robust mechanism for VHE photon production in relativistic jets of these sources.
%over a wide range of cosmic distances.
Future detections with current IACTs, the Cherenkov Telescope Array Observatory~\citep{2023MNRAS.522.5690M} and the LHAASO~\citep{2019arXiv190502773C}  may extend the VHE sample of GRBs and will be able to test the photohadronic scenario in the multi-TeV band.

%\textcolor{red}{ The Large High Altitude Air Shower Observatory (LHAASO)~\citep{LHAASO:2019qtb} is complementary, it has a wide field of view, a high duty cycle, and it has already observed GRB~221009A with photons up to $\sim 13$~TeV~\citep{LHAASO:2023grb221009aSciAdv}. LHAASO can therefore catch bright bursts without rapid IACT-style repointing and test the photohadronic scenario in the multi-TeV band.}
%Together with refined modeling of extreme events such as
%GRB~221009A~\citep{OConnor:2023boat, Veres:2024boat}, these observations will further test
%this unified hadronic picture.

\begin{acknowledgments}
The work of S.S. is partially supported by DGAPA-UNAM (Mexico) Project No.\ IN105326.
\end{acknowledgments}

% =========================================================================
% REFERENCES / BIBLIOGRAPHY
% =========================================================================
\bibliographystyle{aasjournal}
\bibliography{references}

@ARTICLE{2010MNRAS.402..497G,
       author = {{Ghisellini}, G. and {Tavecchio}, F. and {Foschini}, L. and {Ghirlanda}, G. and {Maraschi}, L. and {Celotti}, A.},
        title = "{General physical properties of bright Fermi blazars}",
      journal = {\mnras},
         year = 2010,
        month = feb,
       volume = {402},
       number = {1},
        pages = {497-518},
          doi = {10.1111/j.1365-2966.2009.15898.x},
archivePrefix = {arXiv},
       eprint = {0909.0932},
 primaryClass = {astro-ph.CO},
       adsurl = {https://ui.adsabs.harvard.edu/abs/2010MNRAS.402..497G}
}

@ARTICLE{2024MNRAS.527.5856A,
       author = {{Abe}, H. and {Abe}, S. and {Acciari}, V.~A. and {Agudo}, I. and {Aniello}, T. and {Ansoldi}, S. and {Antonelli}, L.~A. and {Arbet Engels}, A. and {Arcaro}, C. and {Artero}, M. and {Asano}, K. and {Baack}, D. and {Babi{\'c}}, A. and {Baquero}, A. and {Barres de Almeida}, U. and {Barrio}, J.~A. and {Batkovi{\'c}}, I. and {Baxter}, J. and {Becerra Gonz{\'a}lez}, J. and {Bednarek}, W. and {Bernardini}, E. and {Bernete}, J. and {Berti}, A. and {Besenrieder}, J. and {Bigongiari}, C. and {Biland}, A. and {Blanch}, O. and {Bonnoli}, G. and {Bo{\v{s}}njak}, {\v{Z}}. and {Burelli}, I. and {Busetto}, G. and {Campoy-Ordaz}, A. and {Carosi}, A. and {Carosi}, R. and {Carretero-Castrillo}, M. and {Castro-Tirado}, A.~J. and {Ceribella}, G. and {Chai}, Y. and {Cifuentes}, A. and {Cikota}, S. and {Colombo}, E. and {Contreras}, J.~L. and {Cortina}, J. and {Covino}, S. and {D'Amico}, G. and {D'Elia}, V. and {Da Vela}, P. and {Dazzi}, F. and {De Angelis}, A. and {De Lotto}, B. and {Del Popolo}, A. and {Delfino}, M. and {Delgado}, J. and {Mendez}, C. Delgado and {Depaoli}, D. and {Di Pierro}, F. and {Di Venere}, L. and {Prester}, D. Dominis and {Donini}, A. and {Dorner}, D. and {Doro}, M. and {Elsaesser}, D. and {Emery}, G. and {Escudero}, J. and {Fari{\~n}a}, L. and {Fattorini}, A. and {Foffano}, L. and {Font}, L. and {Fukami}, S. and {Fukazawa}, Y. and {L{\'o}pez}, R.~J. Garc{\'\i}a and {Garczarczyk}, M. and {Gasparyan}, S. and {Gaug}, M. and {Giesbrecht Paiva}, J.~G. and {Giglietto}, N. and {Giordano}, F. and {Gliwny}, P. and {Godinovi{\'c}}, N. and {Grau}, R. and {Green}, D. and {Green}, J.~G. and {Hadasch}, D. and {Hahn}, A. and {Hassan}, T. and {Heckmann}, L. and {Herrera}, J. and {Hrupec}, D. and {H{\"u}tten}, M. and {Imazawa}, R. and {Inada}, T. and {Iotov}, R. and {Ishio}, K. and {Jim{\'e}nez Mart{\'\i}nez}, I. and {Jormanainen}, J. and {Kerszberg}, D. and {Kluge}, G.~W. and {Kobayashi}, Y. and {Kouch}, P.~M. and {Kubo}, H. and {Kushida}, J. and {L{\'a}inez Lez{\'a}un}, M. and {Lamastra}, A. and {Leone}, F. and {Lindfors}, E. and {Linhoff}, L. and {Lombardi}, S. and {Longo}, F. and {L{\'o}pez-Coto}, R. and {L{\'o}pez-Moya}, M. and {L{\'o}pez-Oramas}, A. and {Loporchio}, S. and {Lorini}, A. and {Lyard}, E. and {de Oliveira Fraga}, B. Machado and {Majumdar}, P. and {Makariev}, M. and {Maneva}, G. and {Mang}, N. and {Manganaro}, M. and {Mangano}, S. and {Mannheim}, K. and {Mariotti}, M. and {Mart{\'\i}nez}, M. and {Mas-Aguilar}, A. and {Mazin}, D. and {Menchiari}, S. and {Mender}, S. and {Mi{\'c}anovi{\'c}}, S. and {Miceli}, D. and {Miener}, T. and {Miranda}, J.~M. and {Mirzoyan}, R. and {Molero Gonz{\'a}lez}, M. and {Molina}, E. and {Mondal}, H.~A. and {Moralejo}, A. and {Morcuende}, D. and {Nanci}, C. and {Nava}, L. and {Neustroev}, V. and {Rosillo}, M. Nievas and {Nigro}, C. and {Nikoli{\'c}}, L. and {Nilsson}, K. and {Nishijima}, K. and {Ekoume}, T. Njoh and {Noda}, K. and {Nozaki}, S. and {Ohtani}, Y. and {Okumura}, A. and {Otero-Santos}, J. and {Paiano}, S. and {Palatiello}, M. and {Paneque}, D. and {Paoletti}, R. and {Paredes}, J.~M. and {Pavleti{\'c}}, L. and {Pavlovi{\'c}}, D. and {Persic}, M. and {Pihet}, M. and {Pirola}, G. and {Podobnik}, F. and {Moroni}, P.~G. Prada and {Prandini}, E. and {Principe}, G. and {Priyadarshi}, C. and {Rhode}, W. and {Rib{\'o}}, M. and {Rico}, J. and {Righi}, C. and {Sahakyan}, N. and {Saito}, T. and {Satalecka}, K. and {Saturni}, F.~G. and {Schleicher}, B. and {Schmidt}, K. and {Schmuckermaier}, F. and {Schubert}, J.~L. and {Schweizer}, T. and {Sciaccaluga}, A. and {Sitarek}, J. and {Sliusar}, V. and {Sobczynska}, D. and {Spolon}, A. and {Stamerra}, A. and {Stri{\v{s}}kovi{\'c}}, J. and {Strom}, D. and {Strzys}, M. and {Suda}, Y. and {Suutarinen}, S. and {Tajima}, H. and {Takahashi}, M. and {Takeishi}, R. and {Tavecchio}, F. and {Temnikov}, P. and {Terauchi}, K. and {Terzi{\'c}}, T. and {Teshima}, M. and {Tosti}, L.},
        title = "{MAGIC detection of GRB 201216C at z = 1.1}",
      journal = {\mnras},
         year = 2024,
        month = jan,
       volume = {527},
       number = {3},
        pages = {5856-5867},
          doi = {10.1093/mnras/stad2958},
archivePrefix = {arXiv},
       eprint = {2310.06473},
 primaryClass = {astro-ph.HE},
       adsurl = {https://ui.adsabs.harvard.edu/abs/2024MNRAS.527.5856A}
}

@ARTICLE{2019Natur.575..464A,
       author = {{Abdalla}, H. and {Adam}, R. and {Aharonian}, F. and {Ait Benkhali}, F. and {Ang{\"u}ner}, E.~O. and {Arakawa}, M. and {Arcaro}, C. and {Armand}, C. and {Ashkar}, H. and {Backes}, M. and {Barbosa Martins}, V. and {Barnard}, M. and {Becherini}, Y. and {Berge}, D. and {Bernl{\"o}hr}, K. and {Bissaldi}, E. and {Blackwell}, R. and {B{\"o}ttcher}, M. and {Boisson}, C. and {Bolmont}, J. and {Bonnefoy}, S. and {Bregeon}, J. and {Breuhaus}, M. and {Brun}, F. and {Brun}, P. and {Bryan}, M. and {B{\"u}chele}, M. and {Bulik}, T. and {Bylund}, T. and {Capasso}, M. and {Caroff}, S. and {Carosi}, A. and {Casanova}, S. and {Cerruti}, M. and {Chand}, T. and {Chandra}, S. and {Chen}, A. and {Colafrancesco}, S. and {Cury{\l}o}, M. and {Davids}, I.~D. and {Deil}, C. and {Devin}, J. and {deWilt}, P. and {Dirson}, L. and {Djannati-Ata{\"\i}}, A. and {Dmytriiev}, A. and {Donath}, A. and {Doroshenko}, V. and {Dyks}, J. and {Egberts}, K. and {Emery}, G. and {Ernenwein}, J.-P. and {Eschbach}, S. and {Feijen}, K. and {Fegan}, S. and {Fiasson}, A. and {Fontaine}, G. and {Funk}, S. and {F{\"u}{\ss}ling}, M. and {Gabici}, S. and {Gallant}, Y.~A. and {Gat{\'e}}, F. and {Giavitto}, G. and {Giunti}, L. and {Glawion}, D. and {Glicenstein}, J.~F. and {Gottschall}, D. and {Grondin}, M.-H. and {Hahn}, J. and {Haupt}, M. and {Heinzelmann}, G. and {Henri}, G. and {Hermann}, G. and {Hinton}, J.~A. and {Hofmann}, W. and {Hoischen}, C. and {Holch}, T.~L. and {Holler}, M. and {Horns}, D. and {Huber}, D. and {Iwasaki}, H. and {Jamrozy}, M. and {Jankowsky}, D. and {Jankowsky}, F. and {Jardin-Blicq}, A. and {Jung-Richardt}, I. and {Kastendieck}, M.~A. and {Katarzy{\'n}ski}, K. and {Katsuragawa}, M. and {Katz}, U. and {Khangulyan}, D. and {Kh{\'e}lifi}, B. and {King}, J. and {Klepser}, S. and {Klu{\'z}niak}, W. and {Komin}, Nu. and {Kosack}, K. and {Kostunin}, D. and {Kreter}, M. and {Lamanna}, G. and {Lemi{\`e}re}, A. and {Lemoine-Goumard}, M. and {Lenain}, J.-P. and {Leser}, E. and {Levy}, C. and {Lohse}, T. and {Lypova}, I. and {Mackey}, J. and {Majumdar}, J. and {Malyshev}, D. and {Marandon}, V. and {Marcowith}, A. and {Mares}, A. and {Mariaud}, C. and {Mart{\'\i}-Devesa}, G. and {Marx}, R. and {Maurin}, G. and {Meintjes}, P.~J. and {Mitchell}, A.~M.~W. and {Moderski}, R. and {Mohamed}, M. and {Mohrmann}, L. and {Moore}, C. and {Moulin}, E. and {Muller}, J. and {Murach}, T. and {Nakashima}, S. and {de Naurois}, M. and {Ndiyavala}, H. and {Niederwanger}, F. and {Niemiec}, J. and {Oakes}, L. and {O'Brien}, P. and {Odaka}, H. and {Ohm}, S. and {de Ona Wilhelmi}, E. and {Ostrowski}, M. and {Oya}, I. and {Panter}, M. and {Parsons}, R.~D. and {Perennes}, C. and {Petrucci}, P.-O. and {Peyaud}, B. and {Piel}, Q. and {Pita}, S. and {Poireau}, V. and {Priyana Noel}, A. and {Prokhorov}, D.~A. and {Prokoph}, H. and {P{\"u}hlhofer}, G. and {Punch}, M. and {Quirrenbach}, A. and {Raab}, S. and {Rauth}, R. and {Reimer}, A. and {Reimer}, O. and {Remy}, Q. and {Renaud}, M. and {Rieger}, F. and {Rinchiuso}, L. and {Romoli}, C. and {Rowell}, G. and {Rudak}, B. and {Ruiz-Velasco}, E. and {Sahakian}, V. and {Sailer}, S. and {Saito}, S. and {Sanchez}, D.~A. and {Santangelo}, A. and {Sasaki}, M. and {Schlickeiser}, R. and {Sch{\"u}ssler}, F. and {Schulz}, A. and {Schutte}, H.~M. and {Schwanke}, U. and {Schwemmer}, S. and {Seglar-Arroyo}, M. and {Senniappan}, M. and {Seyffert}, A.~S. and {Shafi}, N. and {Shiningayamwe}, K. and {Simoni}, R. and {Sinha}, A. and {Sol}, H. and {Specovius}, A. and {Spir-Jacob}, M. and {Stawarz}, {\L}. and {Steenkamp}, R. and {Stegmann}, C. and {Steppa}, C. and {Takahashi}, T. and {Tavernier}, T. and {Taylor}, A.~M. and {Terrier}, R. and {Tiziani}, D. and {Tluczykont}, M. and {Trichard}, C. and {Tsirou}, M. and {Tsuji}, N. and {Tuffs}, R.},
        title = "{A very-high-energy component deep in the {\ensuremath{\gamma}}-ray burst afterglow}",
      journal = {\nat},
         year = 2019,
        month = nov,
       volume = {575},
       number = {7783},
        pages = {464-467},
          doi = {10.1038/s41586-019-1743-9},
archivePrefix = {arXiv},
       eprint = {1911.08961},
 primaryClass = {astro-ph.HE},
       adsurl = {https://ui.adsabs.harvard.edu/abs/2019Natur.575..464A}
}

@ARTICLE{2019Natur.575..459M,
       author = {{MAGIC Collaboration} and {Acciari}, V.~A. and {Ansoldi}, S. and {Antonelli}, L.~A. and {Engels}, A. Arbet and {Baack}, D. and {Babi{\'c}}, A. and {Banerjee}, B. and {Barres de Almeida}, U. and {Barrio}, J.~A. and {Becerra Gonz{\'a}lez}, J. and {Bednarek}, W. and {Bellizzi}, L. and {Bernardini}, E. and {Berti}, A. and {Besenrieder}, J. and {Bhattacharyya}, W. and {Bigongiari}, C. and {Biland}, A. and {Blanch}, O. and {Bonnoli}, G. and {Bo{\v{s}}njak}, {\v{Z}}. and {Busetto}, G. and {Carosi}, R. and {Ceribella}, G. and {Chai}, Y. and {Chilingaryan}, A. and {Cikota}, S. and {Colak}, S.~M. and {Colin}, U. and {Colombo}, E. and {Contreras}, J.~L. and {Cortina}, J. and {Covino}, S. and {D'Elia}, V. and {da Vela}, P. and {Dazzi}, F. and {de Angelis}, A. and {de Lotto}, B. and {Delfino}, M. and {Delgado}, J. and {Depaoli}, D. and {di Pierro}, F. and {di Venere}, L. and {Do Souto Espi{\~n}eira}, E. and {Dominis Prester}, D. and {Donini}, A. and {Dorner}, D. and {Doro}, M. and {Elsaesser}, D. and {Fallah Ramazani}, V. and {Fattorini}, A. and {Ferrara}, G. and {Fidalgo}, D. and {Foffano}, L. and {Fonseca}, M.~V. and {Font}, L. and {Fruck}, C. and {Fukami}, S. and {Garc{\'\i}a L{\'o}pez}, R.~J. and {Garczarczyk}, M. and {Gasparyan}, S. and {Gaug}, M. and {Giglietto}, N. and {Giordano}, F. and {Godinovi{\'c}}, N. and {Green}, D. and {Guberman}, D. and {Hadasch}, D. and {Hahn}, A. and {Herrera}, J. and {Hoang}, J. and {Hrupec}, D. and {H{\"u}tten}, M. and {Inada}, T. and {Inoue}, S. and {Ishio}, K. and {Iwamura}, Y. and {Jouvin}, L. and {Kerszberg}, D. and {Kubo}, H. and {Kushida}, J. and {Lamastra}, A. and {Lelas}, D. and {Leone}, F. and {Lindfors}, E. and {Lombardi}, S. and {Longo}, F. and {L{\'o}pez}, M. and {L{\'o}pez-Coto}, R. and {L{\'o}pez-Oramas}, A. and {Loporchio}, S. and {Machado de Oliveira Fraga}, B. and {Maggio}, C. and {Majumdar}, P. and {Makariev}, M. and {Mallamaci}, M. and {Maneva}, G. and {Manganaro}, M. and {Mannheim}, K. and {Maraschi}, L. and {Mariotti}, M. and {Mart{\'\i}nez}, M. and {Mazin}, D. and {Mi{\'c}anovi{\'c}}, S. and {Miceli}, D. and {Minev}, M. and {Miranda}, J.~M. and {Mirzoyan}, R. and {Molina}, E. and {Moralejo}, A. and {Morcuende}, D. and {Moreno}, V. and {Moretti}, E. and {Munar-Adrover}, P. and {Neustroev}, V. and {Nigro}, C. and {Nilsson}, K. and {Ninci}, D. and {Nishijima}, K. and {Noda}, K. and {Nogu{\'e}s}, L. and {Nozaki}, S. and {Paiano}, S. and {Palatiello}, M. and {Paneque}, D. and {Paoletti}, R. and {Paredes}, J.~M. and {Pe{\~n}il}, P. and {Peresano}, M. and {Persic}, M. and {Moroni}, P.~G. Prada and {Prandini}, E. and {Puljak}, I. and {Rhode}, W. and {Rib{\'o}}, M. and {Rico}, J. and {Righi}, C. and {Rugliancich}, A. and {Saha}, L. and {Sahakyan}, N. and {Saito}, T. and {Sakurai}, S. and {Satalecka}, K. and {Schmidt}, K. and {Schweizer}, T. and {Sitarek}, J. and {{\v{S}}nidari{\'c}}, I. and {Sobczynska}, D. and {Somero}, A. and {Stamerra}, A. and {Strom}, D. and {Strzys}, M. and {Suda}, Y. and {Suri{\'c}}, T. and {Takahashi}, M. and {Tavecchio}, F. and {Temnikov}, P. and {Terzi{\'c}}, T. and {Teshima}, M. and {Torres-Alb{\`a}}, N. and {Tosti}, L. and {Vagelli}, V. and {van Scherpenberg}, J. and {Vanzo}, G. and {Vazquez Acosta}, M. and {Vigorito}, C.~F. and {Vitale}, V. and {Vovk}, I. and {Will}, M. and {Zari{\'c}}, D. and {Nava}, L. and {Veres}, P. and {Bhat}, P.~N. and {Briggs}, M.~S. and {Cleveland}, W.~H. and {Hamburg}, R. and {Hui}, C.~M. and {Mailyan}, B. and {Preece}, R.~D. and {Roberts}, O.~J. and {von Kienlin}, A. and {Wilson-Hodge}, C.~A. and {Kocevski}, D. and {Arimoto}, M. and {Tak}, D. and {Asano}, K. and {Axelsson}, M. and {Barbiellini}, G. and {Bissaldi}, E. and {Dirirsa}, F. Fana and {Gill}, R. and {Granot}, J. and {McEnery}, J. and {Omodei}, N. and {Razzaque}, S. and {Piron}, F. and {Racusin}, J.~L. and {Thompson}, D.~J. and {Campana}, S.},
        title = "{Observation of inverse Compton emission from a long {\ensuremath{\gamma}}-ray burst}",
      journal = {\nat},
         year = 2019,
        month = nov,
       volume = {575},
       number = {7783},
        pages = {459-463},
          doi = {10.1038/s41586-019-1754-6},
archivePrefix = {arXiv},
       eprint = {2006.07251},
 primaryClass = {astro-ph.HE},
       adsurl = {https://ui.adsabs.harvard.edu/abs/2019Natur.575..459M}
}

@ARTICLE{2021Sci...372.1081H,
       author = {{H.~E.~S.~S. Collaboration} and {Abdalla}, H. and {Aharonian}, F. and {Ait Benkhali}, F. and {Ang{\"u}ner}, E.~O. and {Arcaro}, C. and {Armand}, C. and {Armstrong}, T. and {Ashkar}, H. and {Backes}, M. and {Baghmanyan}, V. and {Barbosa Martins}, V. and {Barnacka}, A. and {Barnard}, M. and {Becherini}, Y. and {Berge}, D. and {Bernl{\"o}hr}, K. and {Bi}, B. and {Bissaldi}, E. and {B{\"o}ttcher}, M. and {Boisson}, C. and {Bolmont}, J. and {de Bony de Lavergne}, M. and {Breuhaus}, M. and {Brun}, F. and {Brun}, P. and {Bryan}, M. and {B{\"u}chele}, M. and {Bulik}, T. and {Bylund}, T. and {Caroff}, S. and {Carosi}, A. and {Casanova}, S. and {Chand}, T. and {Chandra}, S. and {Chen}, A. and {Cotter}, G. and {Cury{\l}o}, M. and {Damascene Mbarubucyeye}, J. and {Davids}, I.~D. and {Davies}, J. and {Deil}, C. and {Devin}, J. and {Dirson}, L. and {Djannati-Ata{\"\i}}, A. and {Dmytriiev}, A. and {Donath}, A. and {Doroshenko}, V. and {Dreyer}, L. and {Duffy}, C. and {Dyks}, J. and {Egberts}, K. and {Eichhorn}, F. and {Einecke}, S. and {Emery}, G. and {Ernenwein}, J.-P. and {Feijen}, K. and {Fegan}, S. and {Fiasson}, A. and {Fichet de Clairfontaine}, G. and {Fontaine}, G. and {Funk}, S. and {F{\"u}{\ss}ling}, M. and {Gabici}, S. and {Gallant}, Y.~A. and {Giavitto}, G. and {Giunti}, L. and {Glawion}, D. and {Glicenstein}, J.~F. and {Grondin}, M.-H. and {Hahn}, J. and {Haupt}, M. and {Hermann}, G. and {Hinton}, J.~A. and {Hofmann}, W. and {Hoischen}, C. and {Holch}, T.~L. and {Holler}, M. and {H{\"o}rbe}, M. and {Horns}, D. and {Huber}, D. and {Jamrozy}, M. and {Jankowsky}, D. and {Jankowsky}, F. and {Jardin-Blicq}, A. and {Joshi}, V. and {Jung-Richardt}, I. and {Kasai}, E. and {Kastendieck}, M.~A. and {Katarzy{\'n}ski}, K. and {Katz}, U. and {Khangulyan}, D. and {Kh{\'e}lifi}, B. and {Klepser}, S. and {Klu{\'z}niak}, W. and {Komin}, Nu. and {Konno}, R. and {Kosack}, K. and {Kostunin}, D. and {Kreter}, M. and {Lamanna}, G. and {Lemi{\`e}re}, A. and {Lemoine-Goumard}, M. and {Lenain}, J.-P. and {Leuschner}, F. and {Levy}, C. and {Lohse}, T. and {Lypova}, I. and {Mackey}, J. and {Majumdar}, J. and {Malyshev}, D. and {Malyshev}, D. and {Marandon}, V. and {Marchegiani}, P. and {Marcowith}, A. and {Mares}, A. and {Mart{\'\i}-Devesa}, G. and {Marx}, R. and {Maurin}, G. and {Meintjes}, P.~J. and {Meyer}, M. and {Mitchell}, A. and {Moderski}, R. and {Mohrmann}, L. and {Montanari}, A. and {Moore}, C. and {Morris}, P. and {Moulin}, E. and {Muller}, J. and {Murach}, T. and {Nakashima}, K. and {Nayerhoda}, A. and {de Naurois}, M. and {Ndiyavala}, H. and {Niemiec}, J. and {Oakes}, L. and {O'Brien}, P. and {Odaka}, H. and {Ohm}, S. and {Olivera-Nieto}, L. and {de Ona Wilhelmi}, E. and {Ostrowski}, M. and {Panny}, S. and {Panter}, M. and {Parsons}, R.~D. and {Peron}, G. and {Peyaud}, B. and {Piel}, Q. and {Pita}, S. and {Poireau}, V. and {Priyana Noel}, A. and {Prokhorov}, D.~A. and {Prokoph}, H. and {P{\"u}hlhofer}, G. and {Punch}, M. and {Quirrenbach}, A. and {Raab}, S. and {Rauth}, R. and {Reichherzer}, P. and {Reimer}, A. and {Reimer}, O. and {Remy}, Q. and {Renaud}, M. and {Rieger}, F. and {Rinchiuso}, L. and {Romoli}, C. and {Rowell}, G. and {Rudak}, B. and {Ruiz-Velasco}, E. and {Sahakian}, V. and {Sailer}, S. and {Salzmann}, H. and {Sanchez}, D.~A. and {Santangelo}, A. and {Sasaki}, M. and {Scalici}, M. and {Sch{\"a}fer}, J. and {Sch{\"u}ssler}, F. and {Schutte}, H.~M. and {Schwanke}, U. and {Seglar-Arroyo}, M. and {Senniappan}, M. and {Seyffert}, A.~S. and {Shafi}, N. and {Shapopi}, J.~N.~S. and {Shiningayamwe}, K. and {Simoni}, R. and {Sinha}, A. and {Sol}, H. and {Specovius}, A. and {Spencer}, S. and {Spir-Jacob}, M. and {Stawarz}, {\L}. and {Sun}, L. and {Steenkamp}, R. and {Stegmann}, C. and {Steinmassl}, S. and {Steppa}, C. and {Takahashi}, T. and {Tam}, T.},
        title = "{Revealing x-ray and gamma ray temporal and spectral similarities in the GRB 190829A afterglow}",
      journal = {Science},
         year = 2021,
        month = jun,
       volume = {372},
       number = {6546},
        pages = {1081-1085},
          doi = {10.1126/science.abe8560},
archivePrefix = {arXiv},
       eprint = {2106.02510},
 primaryClass = {astro-ph.HE},
       adsurl = {https://ui.adsabs.harvard.edu/abs/2021Sci...372.1081H}
}

@ARTICLE{2023SciA....9J2778C,
       author = {{Cao}, Zhen and {Aharonian}, F. and {An}, Q. and {Axikegu} and {Bai}, Y.~X. and {Bao}, Y.~W. and {Bastieri}, D. and {Bi}, X.~J. and {Bi}, Y.~J. and {Cai}, J.~T. and {Cao}, Q. and {Cao}, W.~Y. and {Cao}, Zhe and {Chang}, J. and {Chang}, J.~F. and {Chen}, A.~M. and {Chen}, E.~S. and {Chen}, Liang and {Chen}, Lin and {Chen}, Long and {Chen}, M.~J. and {Chen}, M.~L. and {Chen}, Q.~H. and {Chen}, S.~H. and {Chen}, S.~Z. and {Chen}, T.~L. and {Chen}, Y. and {Cheng}, N. and {Cheng}, Y.~D. and {Cui}, M.~Y. and {Cui}, S.~W. and {Cui}, X.~H. and {Cui}, Y.~D. and {Dai}, B.~Z. and {Dai}, H.~L. and {Dai}, Z.~G. and {Danzengluobu} and {della Volpe}, D. and {Dong}, X.~Q. and {Duan}, K.~K. and {Fan}, J.~H. and {Fan}, Y.~Z. and {Fang}, J. and {Fang}, K. and {Feng}, C.~F. and {Feng}, L. and {Feng}, S.~H. and {Feng}, X.~T. and {Feng}, Y.~L. and {Gabici}, S. and {Gao}, B. and {Gao}, C.~D. and {Gao}, L.~Q. and {Gao}, Q. and {Gao}, W. and {Gao}, W.~K. and {Ge}, M.~M. and {Geng}, L.~S. and {Giacinti}, G. and {Gong}, G.~H. and {Gou}, Q.~B. and {Gu}, M.~H. and {Guo}, F.~L. and {Guo}, X.~L. and {Guo}, Y.~Q. and {Guo}, Y.~Y. and {Han}, Y.~A. and {He}, H.~H. and {He}, H.~N. and {He}, J.~Y. and {He}, X.~B. and {He}, Y. and {Heller}, M. and {Hor}, Y.~K. and {Hou}, B.~W. and {Hou}, C. and {Hou}, X. and {Hu}, H.~B. and {Hu}, Q. and {Hu}, S.~C. and {Huang}, D.~H. and {Huang}, T.~Q. and {Huang}, W.~J. and {Huang}, X.~T. and {Huang}, X.~Y. and {Huang}, Y. and {Huang}, Z.~C. and {Ji}, X.~L. and {Jia}, H.~Y. and {Jia}, K. and {Jiang}, K. and {Jiang}, X.~W. and {Jiang}, Z.~J. and {Jin}, M. and {Kang}, M.~M. and {Ke}, T. and {Kuleshov}, D. and {Kurinov}, K. and {Li}, B.~B. and {Li}, Cheng and {Li}, Cong and {Li}, D. and {Li}, F. and {Li}, H.~B. and {Li}, H.~C. and {Li}, H.~Y. and {Li}, J. and {Li}, Jian and {Li}, Jie and {Li}, K. and {Li}, W.~L. and {Li}, W.~L. and {Li}, X.~R. and {Li}, Xin and {Li}, Y.~Z. and {Li}, Zhe and {Li}, Zhuo and {Liang}, E.~W. and {Liang}, Y.~F. and {Lin}, S.~J. and {Liu}, B. and {Liu}, C. and {Liu}, D. and {Liu}, H. and {Liu}, H.~D. and {Liu}, J. and {Liu}, J.~L. and {Liu}, J.~Y. and {Liu}, M.~Y. and {Liu}, R.~Y. and {Liu}, S.~M. and {Liu}, W. and {Liu}, Y. and {Liu}, Y.~N. and {Lu}, R. and {Luo}, Q. and {Lv}, H.~K. and {Ma}, B.~Q. and {Ma}, L.~L. and {Ma}, X.~H. and {Mao}, J.~R. and {Min}, Z. and {Mitthumsiri}, W. and {Mu}, H.~J. and {Nan}, Y.~C. and {Neronov}, A. and {Ou}, Z.~W. and {Pang}, B.~Y. and {Pattarakijwanich}, P. and {Pei}, Z.~Y. and {Qi}, M.~Y. and {Qi}, Y.~Q. and {Qiao}, B.~Q. and {Qin}, J.~J. and {Ruffolo}, D. and {S{\'a}iz}, A. and {Semikoz}, D. and {Shao}, C.~Y. and {Shao}, L. and {Shchegolev}, O. and {Sheng}, X.~D. and {Shu}, F.~W. and {Song}, H.~C. and {Stenkin}, Yu. V. and {Stepanov}, V. and {Su}, Y. and {Sun}, Q.~N. and {Sun}, X.~N. and {Sun}, Z.~B. and {Tam}, P.~H.~T. and {Tang}, Q.~W. and {Tang}, Z.~B. and {Tian}, W.~W. and {Wang}, C. and {Wang}, C.~B. and {Wang}, G.~W. and {Wang}, H.~G. and {Wang}, H.~H. and {Wang}, J.~C. and {Wang}, K. and {Wang}, L.~P. and {Wang}, L.~Y. and {Wang}, P.~H. and {Wang}, R. and {Wang}, W. and {Wang}, X.~G. and {Wang}, X.~Y. and {Wang}, Y. and {Wang}, Y.~D. and {Wang}, Y.~J. and {Wang}, Z.~H. and {Wang}, Z.~X. and {Wang}, Zhen and {Wang}, Zheng and {Wei}, D.~M. and {Wei}, J.~J. and {Wei}, Y.~J. and {Wen}, T. and {Wu}, C.~Y. and {Wu}, H.~R.},
        title = "{Very high-energy gamma-ray emission beyond 10 TeV from GRB 221009A}",
      journal = {Science Advances},
         year = 2023,
        month = nov,
       volume = {9},
       number = {46},
          eid = {eadj2778},
        pages = {eadj2778},
          doi = {10.1126/sciadv.adj2778},
archivePrefix = {arXiv},
       eprint = {2310.08845},
 primaryClass = {astro-ph.HE},
       adsurl = {https://ui.adsabs.harvard.edu/abs/2023SciA....9J2778C}
}

@ARTICLE{2008A&A...487..837F,
       author = {{Franceschini}, A. and {Rodighiero}, G. and {Vaccari}, M.},
        title = "{Extragalactic optical-infrared background radiation, its time evolution and the cosmic photon-photon opacity}",
      journal = {\aap},
         year = 2008,
        month = sep,
       volume = {487},
       number = {3},
        pages = {837-852},
          doi = {10.1051/0004-6361:200809691},
archivePrefix = {arXiv},
       eprint = {0805.1841},
 primaryClass = {astro-ph},
       adsurl = {https://ui.adsabs.harvard.edu/abs/2008A&A...487..837F}
}

@ARTICLE{2011MNRAS.410.2556D,
       author = {{Dom{\'\i}nguez}, A. and {Primack}, J.~R. and {Rosario}, D.~J. and {Prada}, F. and {Gilmore}, R.~C. and {Faber}, S.~M. and {Koo}, D.~C. and {Somerville}, R.~S. and {P{\'e}rez-Torres}, M.~A. and {P{\'e}rez-Gonz{\'a}lez}, P. and {Huang}, J.-S. and {Davis}, M. and {Guhathakurta}, P. and {Barmby}, P. and {Conselice}, C.~J. and {Lozano}, M. and {Newman}, J.~A. and {Cooper}, M.~C.},
        title = "{Extragalactic background light inferred from AEGIS galaxy-SED-type fractions}",
      journal = {\mnras},
         year = 2011,
        month = feb,
       volume = {410},
       number = {4},
        pages = {2556-2578},
          doi = {10.1111/j.1365-2966.2010.17631.x},
archivePrefix = {arXiv},
       eprint = {1007.1459},
 primaryClass = {astro-ph.CO},
       adsurl = {https://ui.adsabs.harvard.edu/abs/2011MNRAS.410.2556D}
}

@ARTICLE{2012MNRAS.422.3189G,
       author = {{Gilmore}, Rudy C. and {Somerville}, Rachel S. and {Primack}, Joel R. and {Dom{\'\i}nguez}, Alberto},
        title = "{Semi-analytic modelling of the extragalactic background light and consequences for extragalactic gamma-ray spectra}",
      journal = {\mnras},
         year = 2012,
        month = jun,
       volume = {422},
       number = {4},
        pages = {3189-3207},
          doi = {10.1111/j.1365-2966.2012.20841.x},
archivePrefix = {arXiv},
       eprint = {1104.0671},
 primaryClass = {astro-ph.CO},
       adsurl = {https://ui.adsabs.harvard.edu/abs/2012MNRAS.422.3189G}
}

@ARTICLE{1967PhRv..155.1404G,
       author = {{Gould}, Robert J. and {Schr{\'e}der}, G{\'e}rard P.},
        title = "{Pair Production in Photon-Photon Collisions}",
      journal = {PhRv},
         year = 1967,
        month = mar,
       volume = {155},
       number = {5},
        pages = {1404-1407},
          doi = {10.1103/PhysRev.155.1404},
       adsurl = {https://ui.adsabs.harvard.edu/abs/1967PhRv..155.1404G}
}

@ARTICLE{2009ARA&A..47..523H,
       author = {{Hinton}, J.~A. and {Hofmann}, W.},
        title = "{Teraelectronvolt Astronomy}",
      journal = {\araa},
         year = 2009,
        month = sep,
       volume = {47},
       number = {1},
        pages = {523-565},
          doi = {10.1146/annurev-astro-082708-101816},
archivePrefix = {arXiv},
       eprint = {1006.5210},
 primaryClass = {astro-ph.HE},
       adsurl = {https://ui.adsabs.harvard.edu/abs/2009ARA&A..47..523H}
}

@ARTICLE{Sahu:2019flaring,
  author = {{Sahu}, S. and {L{\'o}pez Fort{\'\i}n}, C.~E. and {Nagataki}, S.},
  title = {Multi-TeV Flaring from High-energy Blazars: An Evidence of the Photohadronic Process},
  journal = {ApJL},
  year = 2019,
  volume = 884,
  pages = {L17}
}

@ARTICLE{2020ApJ...895L..41S,
       author = {{Sahu}, Sarira and L{\'o}pez {Fort{\'\i}n}, Carlos E. L{\'o}pez},
        title = "{Origin of Sub-TeV Afterglow Emission from Gamma-Ray Bursts GRB 190114C and GRB 180720B}",
      journal = {\apjl},
         year = 2020,
        month = jun,
       volume = {895},
       number = {2},
          eid = {L41},
        pages = {L41},
          doi = {10.3847/2041-8213/ab93da},
archivePrefix = {arXiv},
       eprint = {2005.12383},
 primaryClass = {astro-ph.HE},
       adsurl = {https://ui.adsabs.harvard.edu/abs/2020ApJ...895L..41S}
}

@ARTICLE{2022ApJ...929...70S,
       author = {{Sahu}, Sarira and {Valadez Polanco}, Isabel Abigail and {Rajpoot}, Subhash},
        title = "{Very High-energy Afterglow Emission of GRB 190829A: Evidence for Its Hadronic Origin?}",
      journal = {\apj},
         year = 2022,
        month = apr,
       volume = {929},
       number = {1},
          eid = {70},
        pages = {70},
          doi = {10.3847/1538-4357/ac5cc6},
archivePrefix = {arXiv},
       eprint = {2204.04822},
 primaryClass = {astro-ph.HE},
       adsurl = {https://ui.adsabs.harvard.edu/abs/2022ApJ...929...70S}
}

@ARTICLE{2024ApJ...961..224S,
       author = {{Sahu}, Sarira and {Medina-Carrillo}, B. and {P{\'a}ez-S{\'a}nchez}, D.~I. and {S{\'a}nchez-Col{\'o}n}, G. and {Rajpoot}, Subhash},
        title = "{A Photohadronic Interpretation of H.E.S.S. Afterglow Observations of GRB 221009A}",
      journal = {\apj},
         year = 2024,
        month = feb,
       volume = {961},
       number = {2},
          eid = {224},
        pages = {224},
          doi = {10.3847/1538-4357/ad175f},
archivePrefix = {arXiv},
       eprint = {2312.12284},
 primaryClass = {astro-ph.HE},
       adsurl = {https://ui.adsabs.harvard.edu/abs/2024ApJ...961..224S}
}

@article{Huang_2022,
doi = {10.3847/1538-4357/ac6d52},
url = {https://doi.org/10.3847/1538-4357/ac6d52},
year = {2022},
month = {jun},
publisher = {The American Astronomical Society},
volume = {931},
number = {2},
pages = {150},
author = {Huang, Yan},
title = {Time-dependent Numerical Model for Studying the Very-high-energy Emissions of Distant Gamma-Ray Burst GRB 201216C},
journal = {ApJ}
}

@ARTICLE{2023JHEAp..37...51S,
       author = {{Sato}, Yuri and {Obayashi}, Kaori and {Theodre Zhang}, B. and {Tanaka}, Shuta J. and {Murase}, Kohta and {Ohira}, Yutaka and {Yamazaki}, Ryo},
        title = "{Synchrotron self-compton emission in the two-component jet model for gamma-ray bursts}",
      journal = {JHEAp},
         year = 2023,
        month = mar,
       volume = {37},
        pages = {51-61},
          doi = {10.1016/j.jheap.2022.12.004},
archivePrefix = {arXiv},
       eprint = {2208.13987},
 primaryClass = {astro-ph.HE},
       adsurl = {https://ui.adsabs.harvard.edu/abs/2023JHEAp..37...51S}
}

@ARTICLE{1997ApJ...476..232M,
       author = {{M{\'e}sz{\'a}ros}, P. and {Rees}, M.~J.},
        title = "{Optical and Long-Wavelength Afterglow from Gamma-Ray Bursts}",
      journal = {\apj},
         year = 1997,
        month = feb,
       volume = {476},
       number = {1},
        pages = {232-237},
          doi = {10.1086/303625},
archivePrefix = {arXiv},
       eprint = {astro-ph/9606043},
 primaryClass = {astro-ph},
       adsurl = {https://ui.adsabs.harvard.edu/abs/1997ApJ...476..232M}
}

@ARTICLE{1998ApJ...497L..17S,
       author = {{Sari}, Re'em and {Piran}, Tsvi and {Narayan}, Ramesh},
        title = "{Spectra and Light Curves of Gamma-Ray Burst Afterglows}",
      journal = {\apjl},
         year = 1998,
        month = apr,
       volume = {497},
       number = {1},
        pages = {L17-L20},
          doi = {10.1086/311269},
archivePrefix = {arXiv},
       eprint = {astro-ph/9712005},
 primaryClass = {astro-ph},
       adsurl = {https://ui.adsabs.harvard.edu/abs/1998ApJ...497L..17S}
}

@ARTICLE{1999ApJ...519L..17S,
       author = {{Sari}, Re'em and {Piran}, Tsvi and {Halpern}, J.~P.},
        title = "{Jets in Gamma-Ray Bursts}",
      journal = {\apjl},
         year = 1999,
        month = jul,
       volume = {519},
       number = {1},
        pages = {L17-L20},
          doi = {10.1086/312109},
archivePrefix = {arXiv},
       eprint = {astro-ph/9903339},
 primaryClass = {astro-ph},
       adsurl = {https://ui.adsabs.harvard.edu/abs/1999ApJ...519L..17S}
}

@ARTICLE{2019ApJ...883..162F,
       author = {{Fraija}, N. and {Barniol Duran}, R. and {Dichiara}, S. and {Beniamini}, P.},
        title = "{Synchrotron Self-Compton as a Likely Mechanism of Photons beyond the Synchrotron Limit in GRB 190114C}",
      journal = {\apj},
         year = 2019,
        month = oct,
       volume = {883},
       number = {2},
          eid = {162},
        pages = {162},
          doi = {10.3847/1538-4357/ab3ec4},
archivePrefix = {arXiv},
       eprint = {1907.06675},
 primaryClass = {astro-ph.HE},
       adsurl = {https://ui.adsabs.harvard.edu/abs/2019ApJ...883..162F}
}

@ARTICLE{Wang_2019,
       author = {{Wang}, Xiang-Yu and {Liu}, Ruo-Yu and {Zhang}, Hai-Ming and {Xi}, Shao-Qiang and {Zhang}, Bing},
        title = "{Synchrotron Self-Compton Emission from External Shocks as the Origin of the Sub-TeV Emission in GRB 180720B and GRB 190114C}",
      journal = {\apj},
         year = 2019,
        month = oct,
       volume = {884},
       number = {2},
          eid = {117},
        pages = {117},
          doi = {10.3847/1538-4357/ab426c},
archivePrefix = {arXiv},
       eprint = {1905.11312},
 primaryClass = {astro-ph.HE},
       adsurl = {https://ui.adsabs.harvard.edu/abs/2019ApJ...884..117W}
}

@ARTICLE{2019ApJ...880L..27D,
       author = {{Derishev}, Evgeny and {Piran}, Tsvi},
        title = "{The Physical Conditions of the Afterglow Implied by MAGIC{\textquoteright}s Sub-TeV Observations of GRB 190114C}",
      journal = {\apjl},
         year = 2019,
        month = aug,
       volume = {880},
       number = {2},
          eid = {L27},
        pages = {L27},
          doi = {10.3847/2041-8213/ab2d8a},
archivePrefix = {arXiv},
       eprint = {1905.08285},
 primaryClass = {astro-ph.HE},
       adsurl = {https://ui.adsabs.harvard.edu/abs/2019ApJ...880L..27D}
}

@article{Nakar_2009,
doi = {10.1088/0004-637X/703/1/675},
url = {https://doi.org/10.1088/0004-637X/703/1/675},
year = {2009},
month = {aug},
publisher = {The American Astronomical Society},
volume = {703},
number = {1},
pages = {675},
author = {Nakar, Ehud and Ando, Shin'ichiro and Sari, Re'em},
title = {KLEIN–NISHINA EFFECTS ON OPTICALLY THIN SYNCHROTRON AND SYNCHROTRON SELF-COMPTON SPECTRUM},
journal = {\apj}
}

@ARTICLE{1997PhRvL..78.2292W,
       author = {{Waxman}, Eli and {Bahcall}, John},
        title = "{High Energy Neutrinos from Cosmological Gamma-Ray Burst Fireballs}",
      journal = {\prl},
         year = 1997,
        month = mar,
       volume = {78},
       number = {12},
        pages = {2292-2295},
          doi = {10.1103/PhysRevLett.78.2292},
archivePrefix = {arXiv},
       eprint = {astro-ph/9701231},
 primaryClass = {astro-ph},
       adsurl = {https://ui.adsabs.harvard.edu/abs/1997PhRvL..78.2292W}
}

@ARTICLE{2022ApJ...941L..10M,
       author = {{Murase}, Kohta and {Mukhopadhyay}, Mainak and {Kheirandish}, Ali and {Kimura}, Shigeo S. and {Fang}, Ke},
        title = "{Neutrinos from the Brightest Gamma-Ray Burst?}",
      journal = {\apjl},
         year = 2022,
        month = dec,
       volume = {941},
       number = {1},
          eid = {L10},
        pages = {L10},
          doi = {10.3847/2041-8213/aca3ae},
archivePrefix = {arXiv},
       eprint = {2210.15625},
 primaryClass = {astro-ph.HE},
       adsurl = {https://ui.adsabs.harvard.edu/abs/2022ApJ...941L..10M}
}

@ARTICLE{2023ApJ...955...70I,
       author = {{Isravel}, Hebzibha and {Pe'er}, Asaf and {B{\'e}gu{\'e}}, Damien},
        title = "{Proton Synchrotron Origin of the Very-high-energy Emission of GRB 190114C}",
      journal = {\apj},
         year = 2023,
        month = sep,
       volume = {955},
       number = {1},
          eid = {70},
        pages = {70},
          doi = {10.3847/1538-4357/acec73},
archivePrefix = {arXiv},
       eprint = {2210.02363},
 primaryClass = {astro-ph.HE},
       adsurl = {https://ui.adsabs.harvard.edu/abs/2023ApJ...955...70I}
}

@ARTICLE{2023MNRAS.522.5690M,
       author = {{Mondal}, Tanima and {Pramanick}, Suman and {Resmi}, Lekshmi and {Bose}, Debanjan},
        title = "{Probing gamma-ray burst afterglows with the Cherenkov Telescope Array}",
      journal = {\mnras},
         year = 2023,
        month = jul,
       volume = {522},
       number = {4},
        pages = {5690-5700},
          doi = {10.1093/mnras/stad1388},
archivePrefix = {arXiv},
       eprint = {2212.07874},
 primaryClass = {astro-ph.HE},
          url = {https://ui.adsabs.harvard.edu/abs/2023MNRAS.522.5690M}
}

@BOOK{2018pgrb.book.....Z,
    author = {{Zhang}, Bing},
    place={Cambridge}, 
    publisher={Cambridge University Press}, 
    title = "{The Physics of Gamma-Ray Bursts}",
    year = 2018,
    doi = {10.1017/9781139226530},
    adsurl = {https://ui.adsabs.harvard.edu/abs/2018pgrb.book.....Z}
}

@ARTICLE{2025MNRAS.543.4218B,
       author = {{Barnard}, Monica and {Ghosh}, Ankur and {Joshi}, Jagdish C. and {Razzaque}, Soebur},
        title = "{Modelling multiwavelength afterglows of the VHE-GRB population}",
      journal = {\mnras},
         year = 2025,
        month = nov,
       volume = {543},
       number = {4},
        pages = {4218-4234},
          doi = {10.1093/mnras/staf1684},
archivePrefix = {arXiv},
       eprint = {2505.18041},
 primaryClass = {astro-ph.HE},
       adsurl = {https://ui.adsabs.harvard.edu/abs/2025MNRAS.543.4218B}
}

@ARTICLE{1993A&A...269...67M,
       author = {{Mannheim}, K.},
        title = "{The proton blazar.}",
      journal = {\aap},
         year = 1993,
        month = mar,
       volume = {269},
        pages = {67-76},
          doi = {10.48550/arXiv.astro-ph/9302006},
archivePrefix = {arXiv},
       eprint = {astro-ph/9302006},
 primaryClass = {astro-ph},
       adsurl = {https://ui.adsabs.harvard.edu/abs/1993A&A...269...67M}
}

@ARTICLE{2003APh....18..593M,
       author = {{M{\"u}cke}, A. and {Protheroe}, R.~J. and {Engel}, R. and {Rachen}, J.~P. and {Stanev}, T.},
        title = "{BL Lac objects in the synchrotron proton blazar model}",
      journal = {Astroparticle Physics},
         year = 2003,
        month = mar,
       volume = {18},
       number = {6},
        pages = {593-613},
          doi = {10.1016/S0927-6505(02)00185-8},
archivePrefix = {arXiv},
       eprint = {astro-ph/0206164},
 primaryClass = {astro-ph},
       adsurl = {https://ui.adsabs.harvard.edu/abs/2003APh....18..593M}
}

@ARTICLE{2013ApJ...768...54B,
       author = {{B{\"o}ttcher}, M. and {Reimer}, A. and {Sweeney}, K. and {Prakash}, A.},
        title = "{Leptonic and Hadronic Modeling of Fermi-detected Blazars}",
      journal = {\apj},
         year = 2013,
        month = may,
       volume = {768},
       number = {1},
          eid = {54},
        pages = {54},
          doi = {10.1088/0004-637X/768/1/54},
archivePrefix = {arXiv},
       eprint = {1304.0605},
 primaryClass = {astro-ph.HE},
       adsurl = {https://ui.adsabs.harvard.edu/abs/2013ApJ...768...54B}
}

@ARTICLE{2015MNRAS.448..910C,
       author = {{Cerruti}, M. and {Zech}, A. and {Boisson}, C. and {Inoue}, S.},
        title = "{A hadronic origin for ultra-high-frequency-peaked BL Lac objects}",
      journal = {\mnras},
         year = 2015,
        month = mar,
       volume = {448},
       number = {1},
        pages = {910-927},
          doi = {10.1093/mnras/stu2691},
archivePrefix = {arXiv},
       eprint = {1411.5968},
 primaryClass = {astro-ph.HE},
       adsurl = {https://ui.adsabs.harvard.edu/abs/2015MNRAS.448..910C}
}

@ARTICLE{2019ApJ...884L..17S,
       author = {{Sahu}, Sarira and {L{\'o}pez Fort{\'\i}n}, Carlos E. and {Nagataki}, Shigehiro},
        title = "{Multi-TeV Flaring from High-energy Blazars: An Evidence of the Photohadronic Process}",
      journal = {\apjl},
         year = 2019,
        month = oct,
       volume = {884},
       number = {1},
          eid = {L17},
        pages = {L17},
          doi = {10.3847/2041-8213/ab43c7},
archivePrefix = {arXiv},
       eprint = {1909.10634},
 primaryClass = {astro-ph.HE},
       adsurl = {https://ui.adsabs.harvard.edu/abs/2019ApJ...884L..17S}
}

@ARTICLE{1973ApJ...182L..85K,
       author = {{Klebesadel}, Ray W. and {Strong}, Ian B. and {Olson}, Roy A.},
        title = "{Observations of Gamma-Ray Bursts of Cosmic Origin}",
      journal = {\apjl},
         year = 1973,
        month = jun,
       volume = {182},
        pages = {L85},
          doi = {10.1086/181225},
       adsurl = {https://ui.adsabs.harvard.edu/abs/1973ApJ...182L..85K}
}

@ARTICLE{1999PhR...314..575P,
       author = {{Piran}, T.},
        title = "{Gamma-ray bursts and the fireball model}",
      journal = {\physrep},
         year = 1999,
        month = jun,
       volume = {314},
       number = {6},
        pages = {575-667},
          doi = {10.1016/S0370-1573(98)00127-6},
archivePrefix = {arXiv},
       eprint = {astro-ph/9810256},
 primaryClass = {astro-ph},
       adsurl = {https://ui.adsabs.harvard.edu/abs/1999PhR...314..575P}
}

@ARTICLE{2000ApJ...543..722L,
       author = {{Lloyd}, Nicole M. and {Petrosian}, Vah{\'e}},
        title = "{Synchrotron Radiation as the Source of Gamma-Ray Burst Spectra}",
      journal = {\apj},
         year = 2000,
        month = nov,
       volume = {543},
       number = {2},
        pages = {722-732},
          doi = {10.1086/317125},
archivePrefix = {arXiv},
       eprint = {astro-ph/0007061},
 primaryClass = {astro-ph},
       adsurl = {https://ui.adsabs.harvard.edu/abs/2000ApJ...543..722L}
}

@ARTICLE{2020NatAs...4..174B,
       author = {{Burgess}, J. Michael and {B{\'e}gu{\'e}}, Damien and {Greiner}, Jochen and {Giannios}, Dimitrios and {Bacelj}, Ana and {Berlato}, Francesco},
        title = "{Gamma-ray bursts as cool synchrotron sources}",
      journal = {Nature Astronomy},
         year = 2020,
        month = feb,
       volume = {4},
        pages = {174-179},
          doi = {10.1038/s41550-019-0911-z},
archivePrefix = {arXiv},
       eprint = {1810.06965},
 primaryClass = {astro-ph.HE},
       adsurl = {https://ui.adsabs.harvard.edu/abs/2020NatAs...4..174B}
}

@ARTICLE{2012ApJS..199...18P,
       author = {{Paciesas}, William S. and {Meegan}, Charles A. and {von Kienlin}, Andreas and {Bhat}, P.~N. and {Bissaldi}, Elisabetta and {Briggs}, Michael S. and {Burgess}, J. Michael and {Chaplin}, Vandiver and {Connaughton}, Valerie and {Diehl}, Roland and {Fishman}, Gerald J. and {Fitzpatrick}, Gerard and {Foley}, Suzanne and {Gibby}, Melissa and {Giles}, Misty and {Goldstein}, Adam and {Greiner}, Jochen and {Gruber}, David and {Guiriec}, Sylvain and {van der Horst}, Alexander J. and {Kippen}, R. Marc and {Kouveliotou}, Chryssa and {Lichti}, Giselher and {Lin}, Lin and {McBreen}, Sheila and {Preece}, Robert D. and {Rau}, Arne and {Tierney}, Dave and {Wilson-Hodge}, Colleen},
        title = "{The Fermi GBM Gamma-Ray Burst Catalog: The First Two Years}",
      journal = {\apjs},
         year = 2012,
        month = mar,
       volume = {199},
       number = {1},
          eid = {18},
        pages = {18},
          doi = {10.1088/0067-0049/199/1/18},
archivePrefix = {arXiv},
       eprint = {1201.3099},
 primaryClass = {astro-ph.HE},
       adsurl = {https://ui.adsabs.harvard.edu/abs/2012ApJS..199...18P}
}

@ARTICLE{2024Univ...10...57V,
       author = {{Vigliano}, Alessandro Armando and {Longo}, Francesco},
        title = "{Gamma-ray Bursts: 50 Years and Counting!}",
      journal = {Universe},
         year = 2024,
        month = jan,
       volume = {10},
       number = {2},
          eid = {57},
        pages = {57},
          doi = {10.3390/universe10020057},
       adsurl = {https://ui.adsabs.harvard.edu/abs/2024Univ...10...57V}
}

@ARTICLE{1993ApJ...413L.101K,
       author = {{Kouveliotou}, Chryssa and {Meegan}, Charles A. and {Fishman}, Gerald J. and {Bhat}, Narayana P. and {Briggs}, Michael S. and {Koshut}, Thomas M. and {Paciesas}, William S. and {Pendleton}, Geoffrey N.},
        title = "{Identification of Two Classes of Gamma-Ray Bursts}",
      journal = {\apjl},
         year = 1993,
        month = aug,
       volume = {413},
        pages = {L101},
          doi = {10.1086/186969},
       adsurl = {https://ui.adsabs.harvard.edu/abs/1993ApJ...413L.101K}
}

@article{Chiang_1999,
doi = {10.1086/306789},
url = {https://doi.org/10.1086/306789},
year = {1999},
month = {feb},
publisher = {},
volume = {512},
number = {2},
pages = {699},
author = {Chiang, James and Dermer, Charles D.},
title = {Synchrotron and Synchrotron Self-Compton Emission and the Blast-Wave Model of Gamma-Ray Bursts},
journal = {ApJ}
}

@ARTICLE{2000ApJ...537..785D,
       author = {{Dermer}, Charles D. and {Chiang}, James and {Mitman}, Kurt E.},
        title = "{Beaming, Baryon Loading, and the Synchrotron Self-Compton Component in Gamma-Ray Bursts}",
      journal = {\apj},
         year = 2000,
        month = jul,
       volume = {537},
       number = {2},
        pages = {785-795},
          doi = {10.1086/309061},
archivePrefix = {arXiv},
       eprint = {astro-ph/9910240},
 primaryClass = {astro-ph},
       adsurl = {https://ui.adsabs.harvard.edu/abs/2000ApJ...537..785D}
}

@article{Barlow:2003asy,
    author = "Barlow, Roger",
    title = "{Asymmetric systematic errors}",
    eprint = "physics/0306138",
    archivePrefix = "arXiv",
    reportNumber = "MAN-HEP-03-02",
    month = "6",
    year = "2003"
}

@ARTICLE{1994ApJ...421..153S,
       author = {{Sikora}, Marek and {Begelman}, Mitchell C. and {Rees}, Martin J.},
        title = "{Comptonization of Diffuse Ambient Radiation by a Relativistic Jet: The Source of Gamma Rays from Blazars?}",
      journal = {\apj},
         year = 1994,
        month = jan,
       volume = {421},
        pages = {153},
          doi = {10.1086/173633},
       adsurl = {https://ui.adsabs.harvard.edu/abs/1994ApJ...421..153S}
}

@ARTICLE{1993ApJ...416..458D,
       author = {{Dermer}, Charles D. and {Schlickeiser}, Reinhard},
        title = "{Model for the High-Energy Emission from Blazars}",
      journal = {\apj},
         year = 1993,
        month = oct,
       volume = {416},
        pages = {458},
          doi = {10.1086/173251},
       adsurl = {https://ui.adsabs.harvard.edu/abs/1993ApJ...416..458D}
}

@ARTICLE{1998ApJ...502L..13T,
       author = {{Totani}, Tomonori},
        title = "{Very Strong TeV Emission as Gamma-Ray Burst Afterglows}",
      journal = {\apjl},
         year = 1998,
        month = jul,
       volume = {502},
       number = {1},
        pages = {L13-L16},
          doi = {10.1086/311489},
archivePrefix = {arXiv},
       eprint = {astro-ph/9805264},
 primaryClass = {astro-ph},
       adsurl = {https://ui.adsabs.harvard.edu/abs/1998ApJ...502L..13T}
}

@ARTICLE{2010ApJ...724L.109R,
       author = {{Razzaque}, Soebur},
        title = "{A Leptonic-Hadronic Model for the Afterglow of Gamma-ray Burst 090510}",
      journal = {\apjl},
         year = 2010,
        month = nov,
       volume = {724},
       number = {1},
        pages = {L109-L112},
          doi = {10.1088/2041-8205/724/1/L109},
archivePrefix = {arXiv},
       eprint = {1004.3330},
 primaryClass = {astro-ph.HE},
       adsurl = {https://ui.adsabs.harvard.edu/abs/2010ApJ...724L.109R}
}

@ARTICLE{2023ApJ...956...12I,
       author = {{Isravel}, Hebzibha and {B{\'e}gu{\'e}}, Damien and {Pe'er}, Asaf},
        title = "{Hybrid Emission Modeling of GRB 221009A: Shedding Light on TeV Emission Origins in Long GRBs}",
      journal = {\apj},
         year = 2023,
        month = oct,
       volume = {956},
       number = {1},
          eid = {12},
        pages = {12},
          doi = {10.3847/1538-4357/acefcd},
archivePrefix = {arXiv},
       eprint = {2308.06994},
 primaryClass = {astro-ph.HE},
       adsurl = {https://ui.adsabs.harvard.edu/abs/2023ApJ...956...12I}
}

@article{Zhang_2023,
doi = {10.3847/2041-8213/acc79f},
url = {https://doi.org/10.3847/2041-8213/acc79f},
year = {2023},
month = {apr},
publisher = {The American Astronomical Society},
volume = {947},
number = {1},
pages = {L14},
author = {Zhang, B. Theodore and Murase, Kohta and Ioka, Kunihito and Song, Deheng and Yuan, Chengchao and Mészáros, Péter},
title = {External Inverse-compton and Proton Synchrotron Emission from the Reverse Shock as the Origin of VHE Gamma Rays from the Hyper-bright GRB 221009A},
journal = {ApJL}
}

@ARTICLE{2024ApJ...977..242K,
       author = {{Klinger}, Marc and {Yuan}, Chengchao and {Taylor}, Andrew M. and {Winter}, Walter},
        title = "{Leptohadronic Scenarios for TeV Extensions of Gamma-Ray Burst Afterglow Spectra}",
      journal = {\apj},
         year = 2024,
        month = dec,
       volume = {977},
       number = {2},
          eid = {242},
        pages = {242},
          doi = {10.3847/1538-4357/ad9392},
archivePrefix = {arXiv},
       eprint = {2403.13902},
 primaryClass = {astro-ph.HE},
       adsurl = {https://ui.adsabs.harvard.edu/abs/2024ApJ...977..242K}
}

@ARTICLE{2020ApJ...901..132S,
       author = {{Sahu}, Sarira and {L{\'o}pez Fort{\'\i}n}, Carlos E. and {Casta{\~n}eda Hern{\'a}ndez}, Luis H. and {Nagataki}, Shigehiro and {Rajpoot}, Subhash},
        title = "{A Two-zone Photohadronic Scenario for EHBL-like Behavior of Mrk 501}",
      journal = {\apj},
         year = 2020,
        month = oct,
       volume = {901},
       number = {2},
          eid = {132},
        pages = {132},
          doi = {10.3847/1538-4357/abb089},
archivePrefix = {arXiv},
       eprint = {2008.07679},
 primaryClass = {astro-ph.HE},
       adsurl = {https://ui.adsabs.harvard.edu/abs/2020ApJ...901..132S}
}

@ARTICLE{2021ApJ...906...91S,
       author = {{Sahu}, Sarira and {L{\'o}pez Fort{\'\i}n}, Carlos E. and {Casta{\~n}eda Hern{\'a}ndez}, Luis H. and {Rajpoot}, Subhash},
        title = "{A Two-zone Photohadronic Interpretation of the EHBL-like Behavior of the 2016 Multi-TeV Flares of 1ES 1959+650}",
      journal = {\apj},
         year = 2021,
        month = jan,
       volume = {906},
       number = {2},
          eid = {91},
        pages = {91},
          doi = {10.3847/1538-4357/abc9c6},
archivePrefix = {arXiv},
       eprint = {2011.00082},
 primaryClass = {astro-ph.HE},
       adsurl = {https://ui.adsabs.harvard.edu/abs/2021ApJ...906...91S}
}

@ARTICLE{2021ApJ...914..120S,
       author = {{Sahu}, Sarira and {L{\'o}pez Fort{\'\i}n}, Carlos E. and {Valadez Polanco}, Isabel Abigail and {Rajpoot}, Subhash},
        title = "{Extreme HBL-like Behavior of Markarian 421 and Its Two-zone Photohadronic Interpretation}",
      journal = {\apj},
         year = 2021,
        month = jun,
       volume = {914},
       number = {2},
          eid = {120},
        pages = {120},
          doi = {10.3847/1538-4357/abfd9a},
archivePrefix = {arXiv},
       eprint = {2104.11999},
 primaryClass = {astro-ph.HE},
       adsurl = {https://ui.adsabs.harvard.edu/abs/2021ApJ...914..120S}
}

@ARTICLE{2022MNRAS.515.5235S,
       author = {{Sahu}, Sarira and {Valadez Polanco}, Isabel Abigail and {Rajpoot}, Subhash},
        title = "{Photohadronic interpretations of the different incarnations of 1ES 2344+514}",
      journal = {\mnras},
         year = 2022,
        month = oct,
       volume = {515},
       number = {4},
        pages = {5235-5241},
          doi = {10.1093/mnras/stac2093},
archivePrefix = {arXiv},
       eprint = {2207.13932},
 primaryClass = {astro-ph.HE},
       adsurl = {https://ui.adsabs.harvard.edu/abs/2022MNRAS.515.5235S}
}

@ARTICLE{2026EPJC...86..345S,
       author = {{Sahu}, Sarira and {Oliveros}, A.~U. Puga and {P{\'a}ez-S{\'a}nchez}, D.~I. and {S{\'a}nchez-Col{\'o}n}, G. and {Rajpoot}, Subhash and {Mart{\'\i}nez}, M.~E. Iglesias and {Carmenate}, Jose Guerra and {de C{\'o}rdoba}, P. Fern{\'a}ndez and {Lambiase}, Gaetano},
        title = "{Temporary EHBL-like behavior of Markarian 501 during July 2014 VHE flaring}",
      journal = {EPJC},
         year = 2026,
        month = apr,
       volume = {86},
       number = {4},
          eid = {345},
        pages = {345},
          doi = {10.1140/epjc/s10052-026-15580-9},
archivePrefix = {arXiv},
       eprint = {2502.07940},
 primaryClass = {astro-ph.HE},
       adsurl = {https://ui.adsabs.harvard.edu/abs/2026EPJC...86..345S}
}

@ARTICLE{2001ApJ...548..787S,
       author = {{Sari}, Re'em and {Esin}, Ann A.},
        title = "{On the Synchrotron Self-Compton Emission from Relativistic Shocks and Its Implications for Gamma-Ray Burst Afterglows}",
      journal = {\apj},
         year = 2001,
        month = feb,
       volume = {548},
       number = {2},
        pages = {787-799},
          doi = {10.1086/319003},
archivePrefix = {arXiv},
       eprint = {astro-ph/0005253},
 primaryClass = {astro-ph},
       adsurl = {https://ui.adsabs.harvard.edu/abs/2001ApJ...548..787S}
}

\end{document}